\documentclass[
prd,twocolumn,amsmath,amssymb,aps,
superscriptaddress,preprintnumbers,secnumarabic
]{revtex4-2}
\usepackage{comment}

\usepackage{graphicx}
\usepackage{braket,slashed,changepage,placeins,multirow,colortbl,makecell,amsmath,mathtools,array,physics}
\usepackage{xspace}
\usepackage{enumitem}
\usepackage[T1]{fontenc}
\usepackage[utf8]{inputenc}
\usepackage{float}  
\usepackage[colorlinks=true,citecolor=blue,urlcolor=blue,linkcolor=blue,anchorcolor=blue]{hyperref}
\usepackage{bbold}

\def\nn{{\nonumber}}

\begin{document}

\title{Quantifying the Shadow Ambiguity in Deeply Virtual Compton Scattering}

\author{Ian Cloet}
\email{cloet@anl.gov}
\affiliation{Physics Division, Argonne National Laboratory, Lemont, Illinois 60439, USA}

\author{Emil Constantinescu}
\email{emil@anl.gov}
\affiliation{Mathematics and Computer Science Division, Argonne National Laboratory, Lemont, IL 60439, USA}

\author{Arkaprabha Ganguli}
\email{aganguli@anl.gov}
\affiliation{Mathematics and Computer Science Division, Argonne National Laboratory, Lemont, IL 60439, USA}

\author{Eric Moffat}
\email{moffat@anl.gov}
\affiliation{Physics Division, Argonne National Laboratory, Lemont, Illinois 60439, USA}

\author{John Terry}
\email{terryj@anl.gov}
\affiliation{Physics Division, Argonne National Laboratory, Lemont, Illinois 60439, USA}

\begin{abstract}
Deeply virtual Compton scattering (DVCS) is widely considered the golden channel for measuring generalized parton distributions (GPDs). GPDs enter the DVCS amplitude through convolution integrals with a hard kernel. A nonzero deformation of the true GPD can therefore leave the measured Compton form factors (CFFs), and hence the DVCS cross section, unchanged. This creates the so-called shadow ambiguity in constructing the GPDs from DVCS data. In this paper, we demonstrate that Compton Form Factors can be related to GPDs and their underlying double distributions through a linear mapping and that the shadow ambiguity enters in the null space of this linear map. We use this map to quantify how much of each GPD channel the CFFs determine and where in the $(x,\xi)$ plane the shadow ambiguity persists. We compare direct GPD and double-distribution inputs, both at a single scale and with leading- and next-to-leading-order evolution and coefficient functions. At our working numerical precision, the strongest quark constraints lie near the crossover lines $x=\pm\xi$, leaving substantial freedom elsewhere. For example, with double-distribution inputs and leading-order evolution, the CFFs fix about $15\%$ of the allowed variation in the isovector combination $u-d$. When we treat the computed map as exact, our next-to-leading-order analysis finds that, within the retained double-distribution basis, the proton and neutron CFFs determine the input GPDs throughout the sampled domain up to a residual ambiguity in the shape of the $D$-term.
\end{abstract}

\maketitle

\section{Introduction}
\label{sec:introduction}

Generalized Parton Distributions (GPDs) provide non-perturbative information on the correlation between the impact parameter dependence of partons within hadrons and their collinear momentum~\cite{Muller:1994ses,Ji:1996nm,Radyushkin:1997ki,Burkardt:2000za}. Understanding these distributions is a fundamental pillar of the EIC program \cite{Accardi:2012qut,AbdulKhalek:2021gbh}. Their forward limits include ordinary parton distribution functions, while their moments give elastic and energy--momentum-tensor form factors~\cite{Goeke:2001tz,Diehl:2003ny,Belitsky:2005qn}. They connect longitudinal parton momentum to transverse spatial structure~\cite{Burkardt:2000za}, enter the angular-momentum sum rule~\cite{Ji:1996ek}, and encode information about the internal distribution of stress~\cite{Polyakov:2002yz}.

Deeply virtual Compton scattering (DVCS) is a central process in this program~\cite{Ji:1996nm,Radyushkin:1996nd}. In the generalized Bjorken limit, its leading-power amplitude factorizes into perturbatively calculable coefficient functions and GPDs~\cite{Ji:1998xh,Collins:1998be}. Measurements on proton and neutron targets provide complementary flavor sensitivity~\cite{Benali:2020vma}, and the Electron-Ion Collider program motivates extending these studies over a broad range of longitudinal momentum fractions and photon virtualities~\cite{Accardi:2012qut,AbdulKhalek:2021gbh}. Turning this information into a determination of GPDs nevertheless remains a challenging inverse problem~\cite{Kumericki:2016ehc}. The kinematics select the skewness $\xi$, momentum transfer $t$, and hard scale $Q^2$, but the average partonic momentum fraction $x$ is integrated over in the amplitude.

The quantities entering the DVCS amplitude are Compton form factors (CFFs), which can themselves be extracted from observables with varying degrees of theoretical input~\cite{Moutarde:2019tqa}. Even if the CFFs were known exactly, recovering the underlying GPD would require inverting their convolution integrals. At leading order (LO), the imaginary part samples charge-weighted quark combinations on the crossover lines $x=\pm\xi$, whereas the real part contains a principal-value integral over $x$. Polynomiality also relates these projections through a dispersion representation, with a subtraction contribution associated with the $D$-term~\cite{Teryaev:2005uj,Anikin:2007yh,Diehl:2007jb}. While these relations provide additional information, they do not directly determine the full two-variable GPD from its CFFs at a fixed scale.

Phenomenological analyses address this inverse problem through representations that combine theoretical constraints with a tractable set of unknowns. Examples include factorized double-distribution models~\cite{Musatov:1999xp}, dual and conformal-moment representations~\cite{Polyakov:2002wz,Mueller:2005ed}, and fits based on conformal moments or border and skewness functions~\cite{Kumericki:2009uq,Moutarde:2018kwr}. Neural-network representations offer additional flexibility while incorporating known GPD properties~\cite{Dutrieux:2021wll}. Global analyses increasingly combine DVCS with parton distributions, form factors, lattice calculations, and other exclusive measurements~\cite{Guo:2022upw,Guo:2023ahv,Guo:2025muf}. These developments make it necessary to identify which features of an extracted GPD are constrained by the input information and which remain dependent on its representation. A successful description of the fitted observables alone cannot establish uniqueness of the reconstructed function.

The shadow-GPD problem makes this nonuniqueness explicit. In Ref.~\cite{Bertone:2021yyz}, the authors constructed nonzero GPDs with arbitrarily small contributions to DVCS observables, including an analysis of next-to-leading-order effects and scale evolution. Such deformations can change a GPD while remaining invisible, or nearly invisible, to the measured CFFs. The authors of Ref.~\cite{Moffat:2023svr} subsequently examined how evolution constrains explicit shadow constructions. Since a cancellation at one scale need not survive evolution, measurements over a sufficiently broad range of $\xi$ and $Q^2$ can constrain the classes they studied. Together, these investigations establish both the existence of shadow directions and the possibility of exposing some of them through scale dependence. They leave open a quantitative question: how much GPD freedom remains when the search extends beyond particular shadow constructions, and where in the $(x,\xi)$ plane is that freedom concentrated?

Answering this question also requires separating the role of evolution from the relations among different skewness values. The double-distribution (DD) representation implements polynomiality through a common underlying function~\cite{Radyushkin:1998es}, with a separate contribution needed for the highest allowed Mellin-moment powers in the unpolarized case~\cite{Polyakov:1999gs}. Its interpretation as a Radon transform makes these correlations explicit~\cite{Teryaev:2001qm}. Reconstructions extending GPD information from the DGLAP region into the ERBL region demonstrate the substantial content of Lorentz-covariance constraints~\cite{Chouika:2017dhe,DallOlio:2024vjv}. Those results concern knowledge of the GPD in a region, rather than knowledge of its CFF projections. For the DVCS inverse problem, one must therefore distinguish restrictions already supplied by the representation from the additional restrictions supplied by measurements.

In this work, we characterize the shadow ambiguity through the linear map from input-scale GPD deformations to CFF changes. Evolution, the hard convolution, and the DD-to-GPD transformation are all linear operations, so their composition defines a measurement operator. Its kernel contains the exact shadow directions for the included measurements. Directions with a nonzero response that cannot be distinguished reliably from numerical error form an effective shadow space. This distinction between exact and numerical rank is standard in ill-posed linear inverse problems~\cite{Hansen:1998}; here it provides a way to assess systematically which GPD changes DVCS can resolve.

In this analysis, we seek to limit parameterization dependence by representing GPDs, or their underlying double distributions, on flexible grids without prescribing a particular functional shape. We nevertheless assume sufficient smoothness away from possible singular behavior at vanishing momentum fraction, \(x=0\) for GPDs or \(\beta=0\) for double distributions. Numerical errors are estimated by refining the component operations. Our results therefore retain dependence on the assumed smoothness, the choice of norm, and the numerical resolution.

We restrict the present calculation to the unpolarized GPD $H$ and
assume exact knowledge of the real and imaginary parts of the proton
and neutron CFFs at the sampled kinematic points. We compare six
schemes, listed in Table~\ref{tab:cases}. In schemes~1 and~2, we
evaluate the CFFs at the input scale $Q=\mu_0$ using LO coefficient
functions. Schemes~3 and~4 use LO evolution and coefficient
functions, while schemes~5 and~6 use both at NLO. The calculations
with evolution include up to 16 scales. Within each pair, the first
scheme specifies the input GPD values independently at each sampled
skewness. The second obtains the GPDs at all skewness values from
the same DDs through the Radon transform, thereby imposing the
relations required by polynomiality. Treating the sampled CFFs as
exact allows us to examine which GPD deformations they constrain
and how reliably the resulting CFF changes can be distinguished
from numerical error.

We count the input directions determined by the CFFs in each
isospin block and map the remaining freedom in the $(x,\xi)$ plane
for each quark flavor combination and the gluon. Within
each representation, the fixed fraction gives the share of its
allowed GPD variation that the CFFs determine. Even with exact
CFFs, many input GPD deformations produce changes in the CFFs
that are smaller than the estimated numerical error in the map.
At the numerical precision of our analysis, evolution provides additional sensitivity
to the gluon through its mixing with the quark singlet, while
substantial freedom remains away from the crossover lines. In the
DD calculations with evolution, the largest contribution to the
numerical error near the refinement threshold comes from the
evolution grid in $x$. When we treat the computed map as exact,
the NLO proton and neutron CFFs determine the input GPDs throughout
the sampled domain within the retained DD basis, up to a residual
ambiguity in the shape of the independent $D$-term.

Our DVCS analysis provides a baseline for assessing additional
sources of information. Forward-limit constraints, form-factor
sum rules, and exclusive processes with different $x$
sensitivity~\cite{Qiu:2023mrm} can probe combinations beyond those
resolved here. Lattice approaches supply complementary information
on moments and momentum-fraction
dependence~\cite{Ji:2013dva,Bhattacharya:2022aob,HadStruc:2026ldh},
and their combination with phenomenological inputs is already being
investigated~\cite{Riberdy:2023awf}. Establishing how these
ingredients reduce the shadow space is a natural extension of the
present framework.

The paper is organized as follows. Sec.~\ref{sec:qcd-formalism}
reviews the CFFs, evolution, and DD representation used in the analysis.
Sec.~\ref{sec:linear-map} formulates the measurement operator and
the shadow constraints. Sec.~\ref{sec:Numerical} describes the
discretizations, common GPD norm, numerical-error estimates, and criteria
for resolving directions. Sec.~\ref{sec:results} presents the
comparisons with and without evolution and DD structure, together with
the shadow maps and their dependence on numerical precision.
Sec.~\ref{sec:conclusions} summarizes the conclusions and discusses
extensions.

\section{QCD formalism}\label{sec:qcd-formalism}

In this section, we establish the condition under which two distinct input GPDs give the same proton and neutron CFFs over the sampled range of skewness and scale. Section~\ref{sec:qcd-formalism}.1 describes how the CFF $\mathcal H$ enters the DVCS amplitude and how its convolution with the hard coefficient function probes the unpolarized GPD $H$. Section~\ref{sec:gpd-evolution} gives the QCD evolution equations that relate the quark and gluon GPDs at the input scale to those at each measured scale. Section~\ref{sec:double-distribution-representation} introduces the double-distribution representation and shows how the Radon transform and the $D$-term generate the polynomial dependence of the GPD moments on skewness. Finally, Sec.~\ref{sec:shadow-definition} uses these ingredients to define a shadow deformation and the shadow GPD obtained by adding it to the true GPD. The requirement that the deformation leave every sampled CFF unchanged provides the starting point for the linear system constructed in Sec.~\ref{sec:linear-map}.

\subsection{Compton form factors}
The cross section for exclusive photon electroproduction receives contributions from the Bethe--Heitler amplitude, the DVCS amplitude, and their interference,
\begin{align}
d\sigma
\propto
|\mathcal{T}_{\mathrm{BH}}|^2
+
|\mathcal{T}_{\mathrm{DVCS}}|^2
+
2\operatorname{Re}
\left[
\mathcal{T}_{\mathrm{DVCS}}
\mathcal{T}_{\mathrm{BH}}^\ast
\right].
\end{align}
At leading order in QED, the Bethe--Heitler amplitude is determined by the elastic form factors. In the leading-twist approximation considered here, the DVCS amplitude is linear in the four CFFs $\mathcal{H}$, $\mathcal{E}$, $\widetilde{\mathcal{H}}$, and $\widetilde{\mathcal{E}}$. The interference term therefore probes linear combinations of CFFs, while the squared DVCS amplitude contains bilinear combinations
\cite{Belitsky:2001ns,Diehl:2003ny,Belitsky:2005qn}.
A GPD deformation that preserves all four CFFs consequently preserves the cross section at fixed elastic form factors, whereas preserving a particular cross section does not necessarily require each CFF to remain unchanged.

At leading order in the strong coupling, the CFFs are linear convolutions of the corresponding quark GPDs,
\begin{align}
\mathcal{H}(\xi,t,Q)
&=
\int_{-1}^1 dx\, 
C_V^i\left(x,\xi, Q; \mu \right)
H_{i/P}\left(x,\xi,t;\mu\right)\,.
\label{eq:H-cff-convolution}
\end{align}
Here $i$ labels quark flavors, with an implicit sum over $i$, and the integration range $x\in[-1,1]$ is understood. The subscript $i/P$ denotes the distribution for flavor $i$ in the proton. The charge $e_i$ is given in units of the elementary charge, $\xi$ is the skewness, $t$ is the squared momentum transfer to the target, and $Q^2$ is the photon virtuality. The scale $\mu$ denotes the common factorization and renormalization scale.

The vector coefficient function is given by
\begin{align}
C_V^i\left(x,\xi, Q; Q\right)
&= -e_i^2\left[
\frac{1}{x+\xi-i0} + \frac{1}{x-\xi+i0}
 \right],
\label{eq:vector-lo-coefficient}
\end{align}
Here we have set $\mu=Q$.

\subsection{GPD evolution}
\label{sec:gpd-evolution}

The factorization-scale dependence of GPDs is governed by renormalization-group evolution. At fixed $\xi$ and $t$, the evolution equation takes the form
\begin{align}
\frac{d}{d\ln\mu^2}
F_{i/P}\left(x,\xi,t;\mu\right)
&=
\frac{\alpha_s(\mu)}{2\pi}
\int_{-1}^{1}dy\,
K_{ij}\left(x,y,\xi;\mu\right)
\nonumber\\
&\quad\times
F_{j/P}\left(y,\xi,t;\mu\right),
\label{eq:gpd-evolution-general}
\end{align}
where $i,j$ label parton species, including gluons when present, and a sum over $j$ is understood. We reserve $q$ for individual quark flavors. The kernels are appropriate to the GPD channel under consideration. With the factorization and renormalization scales both set to $\mu$, they admit the perturbative expansion
\begin{align}
K_{ij}\left(x,y,\xi;\mu\right)
&=
K_{ij}^{(0)}\left(x,y,\xi\right)
\nonumber\\
&\quad+
\frac{\alpha_s(\mu)}{2\pi}
K_{ij}^{(1)}\left(x,y,\xi\right)
+\mathcal{O}\left(\alpha_s^2\right).
\end{align}
For a fixed number of active flavors, the coefficients $K_{ij}^{(n)}$ have no explicit scale dependence. Beyond leading order, the kernel remaining after extracting the overall factor $\alpha_s(\mu)/(2\pi)$ depends on $\mu$ through the running coupling. The momentum transfer $t$ does not enter the perturbative kernels and remains a spectator under evolution.

For the unpolarized GPD $H$, flavor non-singlet quark combinations evolve independently,
\begin{align}
\frac{d}{d\ln\mu^2}
H_{\mathrm{NS}/P}\left(x,\xi,t;\mu\right)
&=
\frac{\alpha_s(\mu)}{2\pi}
\int_{-1}^{1}dy\,
K_{\mathrm{NS}}\left(x,y,\xi;\mu\right)
\nonumber\\
&\quad\times
H_{\mathrm{NS}/P}\left(y,\xi,t;\mu\right),
\label{eq:NS-evolution}
\end{align}
whereas the quark singlet and gluon distributions mix:
\begin{align}
&\frac{d}{d\ln\mu^2}
\begin{pmatrix}
H_{\Sigma/P}\\
H_{g/P}
\end{pmatrix}
\left(x,\xi,t;\mu\right)
\nonumber\\
&=\frac{\alpha_s(\mu)}{2\pi}
\int_{-1}^{1}dy\,
\begin{pmatrix}
K_{qq} & K_{qg}\\
K_{gq} & K_{gg}
\end{pmatrix}
\left(x,y,\xi;\mu\right)
\nonumber\\
&\quad\times
\begin{pmatrix}
H_{\Sigma/P}\\
H_{g/P}
\end{pmatrix}
\left(y,\xi,t;\mu\right).
\label{eq:singlet-evolution}
\end{align}
Here
\begin{align}
H_{\Sigma/P}\left(x,\xi,t;\mu\right)
&\equiv
\sum_{q=1}^{n_f}\Big[
H_{q/P}\left(x,\xi,t;\mu\right)
\nonumber\\
&\qquad-
H_{q/P}\left(-x,\xi,t;\mu\right)
\Big]
\end{align}
denotes the quark singlet combination, with the antiquark contribution encoded through the negative-$x$ region. The quark entries of the kernel matrix in Eq.~\eqref{eq:singlet-evolution} refer to this singlet combination.

The same evolution equations connect the familiar DGLAP and ERBL descriptions. The regions
\begin{align}
|x|>\xi
\qquad\text{and}\qquad
|x|<\xi
\end{align}
are commonly referred to as the DGLAP and ERBL regions, respectively. Evolution preserves the support and polynomiality of the GPD Mellin moments, as well as continuity at $x=\pm\xi$ for continuous input GPDs
\cite{Radyushkin:1997ki,Bertone:2022frx}.

\subsection{Double-distribution representation}
\label{sec:double-distribution-representation}

Lorentz covariance requires the Mellin moments of GPDs to be polynomials in the skewness $\xi$, with degrees and symmetry properties fixed by the underlying local operators. These polynomiality conditions correlate the GPD at different values of $\xi$ and must therefore be respected in its parameterization. We implement this structure through a common double-distribution representation at the input scale $\mu_0$, supplemented by a separate $D$-term where required to generate the highest allowed power of $\xi$. Suppressing the common scale argument in the double distributions, the double-distribution contribution to the unpolarized quark GPD is
\begin{align}
H_{q/P}\left(x,\xi,t;\mu_0\right)
&=
\mathcal{R}\left[D^H_{q/P}\right]
\left(x,\xi,t;\mu_0\right) \nn \\
& 
+
\theta\left(\xi-|x|\right)
\mathcal{D}^H_{q/P}\left(\frac{x}{\xi},t;\mu_0\right),
\label{eq:dd-radon-representation}
\end{align}
where $\mathcal R$ denotes the Radon transform operator while $\mathcal{D}^H_{q/P}$ denotes the D-term. We define the Radon transform by
\begin{align}
\mathcal{R}\left[D^H_{q/P}\right]
& \left(x,\xi,t;\mu_0\right)
=
\int d\alpha\,d\beta\,
\delta\left(x-\beta-\xi\alpha\right)
\nn\\
&\times
D^H_{q/P}\left(\alpha,\beta,t\right)\, \Theta\left(1-|\beta|-|\alpha|\right).
\label{eq:Radon-def}
\end{align}
Here $\Theta$ is the Heaviside function enforcing the support $|\alpha|+|\beta|\leq 1$. After expanding the double distributions in a fixed basis, the Radon transform in Eq.~\eqref{eq:Radon-def} becomes a linear map from the double-distribution coefficients to the GPD values on the chosen $(x,\xi,t)$ grid.

The symmetry under $\xi\to-\xi$ is implemented by taking the double distributions to be even in $\alpha$,
\begin{align}
D^H_{q/P}\left(-\alpha,\beta,t\right)
=
D^H_{q/P}\left(\alpha,\beta,t\right)\,.
\label{eq:dd-alpha-symmetry}
\end{align}
No definite parity in $\beta$ is imposed on the underlying flavor double distributions, which encode both quark and antiquark contributions.

Polynomiality follows directly from the Radon transform. The $N$th Mellin moment of the double-distribution contribution is
\begin{align}
\int_{-1}^{1}dx\,
x^{N-1} & H_{q/P}\left(x,\xi,t;\mu_0\right) \nn \\
& =
\sum_{k=0}^{N-1}
\binom{N-1}{k}\, \xi^k\, c^{H}_{q/P}\left(N, k, t\right).
\label{eq:dd-polynomiality}
\end{align}
where
\begin{align}
c^H_{q/P}\left(N,k,t\right)
&\equiv
\int d\alpha\,d\beta\,
\Theta\left(1-|\beta|-|\alpha|\right)
\nn\\
&\quad\times
\beta^{N-1-k}\alpha^k
D^H_{q/P}\left(\alpha,\beta,t\right).
\label{eq:dd-moment-coefficients}
\end{align}
The common input-scale argument $\mu_0$ is suppressed in these coefficients.
The moment is therefore a polynomial in $\xi$ of degree at most $N-1$. Polynomiality is not imposed as an additional constraint, but is built into the image of the Radon map. The discrete Radon matrix may consequently be validated by verifying that its Mellin moments exhibit the expected degree truncation without polynomiality being imposed explicitly.

Evenness under $\alpha\to-\alpha$ removes the terms containing odd powers of $\alpha$ from Eq.~\eqref{eq:dd-polynomiality}, giving the required symmetry under $\xi\to-\xi$. The pure double-distribution contribution in Eq.~\eqref{eq:dd-radon-representation} does not generate the highest allowed power in $\xi$ for $H_{q/P}$. That contribution is associated with the $D$-term and is treated separately.

\subsection{Definition of shadow GPDs}
\label{sec:shadow-definition}

We define shadow GPDs as nonzero deformations of a reference set of GPDs that leave the included CFFs unchanged. For each GPD channel, we write
\begin{align}
H_{i/P}^{\mathrm{shadow}}\left(x,\xi,t;\mu\right)
&=
H_{i/P}\left(x,\xi,t;\mu\right)
\nn\\
&\quad+
\delta H_{i/P}\left(x,\xi,t;\mu\right),
\label{eq:shadow-gpd-definition}
\end{align}
where at least one deformation $\delta H_{i/P}$ is nonzero. The reference GPDs satisfy the imposed relations, so the corresponding conditions on the deformations are homogeneous. The deformations must also respect the support and symmetry properties of the GPDs. In the DD schemes, they also satisfy polynomiality by construction.

First, the deformations must give a vanishing contribution to each included CFF:
\begin{align}
\int_{-1}^{1}dx\,
C_V^i\left(x,\xi,Q;\mu\right)
\delta H_{i/P}\left(x,\xi,t;\mu\right)
&=0\,.
\label{eq:shadow-cff-condition}
\end{align}
These conditions apply to both the real and imaginary parts of each included CFF at the kinematics under consideration. For measurements at multiple scales, the deformations are evolved from the common input scale $\mu_0$ using Eq.~\eqref{eq:gpd-evolution-general}, and the conditions are imposed at each included scale with $\mu=Q$.

At the input scale, we express the double-distribution contribution to each deformation as
\begin{align}
\delta H_{q/P}& \left(x,\xi,t;\mu_0\right)
=
\mathcal{R}\left[\delta D_{q/P}\right]
\left(x,\xi,t;\mu_0\right)
\nn\\
&+\theta\left(\xi-|x|\right)
\delta \mathcal{D}^H_{q/P}\left(\frac{x}{\xi},t;\mu_0\right)
\label{eq:shadow-radon-representation}
\end{align}

\section{The Shadow-GPD Problem as a System of Linear Equations}\label{sec:linear-map}

We now demonstrate that the shadow ambiguity can be represented through a system of linear equations. Section~\ref{sec:input-gpd-grid} introduces the grid
on which we represent the GPDs at the input scale $\mu_0$ and specifies
the independent parameters in the direct GPD and double-distribution
representations. For the latter, Sec.~\ref{sec:dd-linear-map} constructs
the matrix that evaluates the Radon contribution at each GPD grid node.
Section~\ref{sec:evolution-linear-map} then gives the matrix that evolves
the input GPDs to each measured scale. Finally,
Sec.~\ref{sec:cff-linear-map} applies the hard convolution to the evolved
GPDs and assembles the real and imaginary parts of the proton and neutron
CFFs into a single measurement matrix $\boldsymbol M$. An exact shadow
deformation therefore corresponds to a parameter change
$\delta\boldsymbol\theta$ satisfying
$\boldsymbol M\,\delta\boldsymbol\theta=\boldsymbol 0$.

\subsection{Grid representation of the input GPDs}
\label{sec:input-gpd-grid}

The CFF at a measured skewness $\xi$ depends on the GPD over the
interval $-1\leq x\leq1$. To characterize the deformations that
preserve the CFFs, we must therefore specify which GPD values can
vary at the input scale $\mu_0$. We work at fixed $t$ and choose a
set of skewness values $\{\xi_k\}$. For each $\xi_k$, we represent
the $x$ dependence of each input distribution by its values at a set
of nodes $x_j(\xi_k)$. The $x$ nodes describe the unknown GPD, while the
pairs $(\xi_k,Q^2)$ specify where the CFFs are sampled.

The crossover points $x=\pm\xi_k$ move as the skewness changes. To
include both points on every grid, we take the nodes $\eta_j$ to be
uniformly spaced on $[-1,1]$ and set $x_j(\xi_k)=x(\eta_j,\xi_k)$,
where
\begin{equation}
  x(\eta,\xi_k)=
  \begin{cases}
    2\xi_k\eta, & |\eta|\leq \tfrac12,\\
    \operatorname{sgn}(\eta)\,\xi_k^{\,2(1-|\eta|)},
       & \tfrac12<|\eta|\leq1 .
  \end{cases}
  \label{eq:input-gpd-grid-coordinate}
\end{equation}
The nodes at $\eta=0,\pm\tfrac12,\pm1$ correspond to
$x=0,\pm\xi_k,\pm1$, respectively. The spacing is uniform in $x$
throughout the ERBL region and uniform in $\ln|x|$ in each DGLAP
region. In particular, the crossover value entering the imaginary
part of the leading-order CFF is a grid value at every sampled
skewness.

At $\mu_0$ we parameterize the charge-even quark distributions
$H^{(+)}_{u/P}$, $H^{(+)}_{d/P}$, and $H^{(+)}_{s/P}$ and the gluon
distribution $H_{g/P}$. Denoting any of these distributions by
$H_{f/P}$, we collect their values at a given skewness into a vector,
\begin{equation}
  \bigl[\boldsymbol H(\xi_k;\mu_0)\bigr]_{(f,j)}
  =H_{f/P}\bigl(x_j(\xi_k),\xi_k,t;\mu_0\bigr).
  \label{eq:input-gpd-grid-vector}
\end{equation}
Each entry thus specifies one parton channel and one momentum
fraction. The charge-even quark distributions are odd in $x$, so
their positive-$x$ values fix their negative-$x$ values and they
vanish at $x=0$. The gluon distribution is even in $x$, leaving its
value at the origin independent. Evolution acts on the vector at
fixed $\xi_k$. The same input vector therefore supplies the GPDs
at each scale $Q$ measured at that skewness.

We consider two choices for the independent parameters
$\boldsymbol\theta$. In the direct GPD representation, we take the
independent GPD values on an $x$ grid at each $\xi_k$ as parameters.
We reconstruct the full $x$ interval by parity and, when the
parameter and evolution grids differ, interpolate between them at
the same skewness. A deformation at one $\xi_k$ can therefore be
specified independently of the distributions at the other skewness
values.

In the DD representation, the parameters are instead the independent
values of the underlying double distributions. For a given parton
channel, the GPD at each node $(x_j(\xi_k),\xi_k)$ is obtained by
integrating the same DD along the line
$x_j(\xi_k)=\beta+\xi_k\alpha$. Changing the skewness changes the
slope of this line, so the vectors $\boldsymbol H(\xi_k;\mu_0)$ at
different skewness values all depend on the common parameter vector
$\boldsymbol d_H$.

We keep the input grids fixed when varying the number of measured
skewness values. A measurement at a second skewness then constrains
a second set of GPD values in the direct representation. In the DD
representation it constrains another set of integrals of the DDs
already probed by the first measurement. We now construct the matrix
that gives these integrals on the GPD grid.

\subsection{The Radon transform as a linear map}
\label{sec:dd-linear-map}

\begin{figure*}[t]
  \centering
  \includegraphics[width=0.325\textwidth]{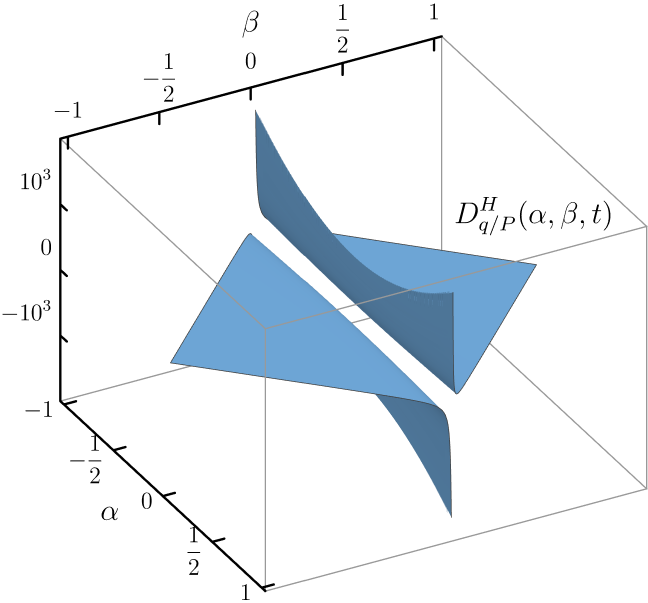}\hfill
  \includegraphics[width=0.325\textwidth]{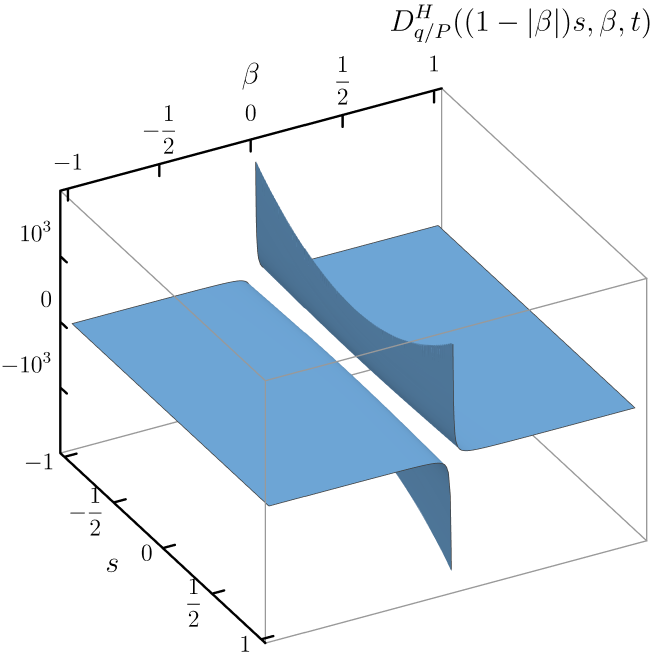}\hfill
  \includegraphics[width=0.325\textwidth]{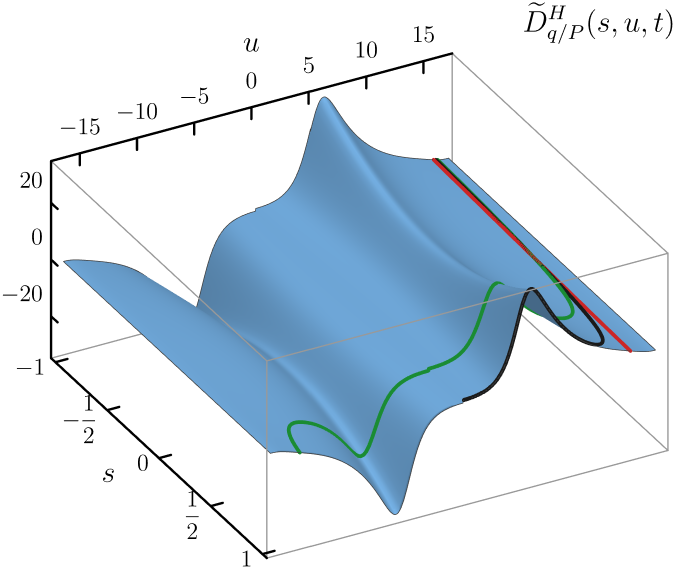}
  \caption{Quark double distribution in the coordinates used for the
Radon transform. The left panel shows $D(\alpha,\beta)$ on its
physical support $|\alpha|+|\beta|\leq1$. The middle panel shows
$D\bigl((1-|\beta|)s,\beta\bigr)$ on the rectangular domain of
Eq.~\eqref{eq:dd-sbeta-coordinates}. The right panel shows the
Jacobian-weighted $\widetilde D(s,u)$ of
Eq.~\eqref{eq:dd-transformed-distribution}, with
$\beta(u)=\beta_0\sinh u$ and $\beta_0=10^{-7}$ for this
illustration. The curves follow $s_\star(u;x,\xi)$ of
Eq.~\eqref{eq:dd-radon-contour-solution} at $x=0.2$ for
$\xi=0.1$ (red, DGLAP), $\xi=0.2$ (black, crossover), and
$\xi=0.3$ (green, ERBL).}
  \label{fig:dd-coordinate-transformations}
\end{figure*}

For each $(x,\xi)$, the Radon transform in
Eq.~\eqref{eq:dd-radon-representation} integrates the DD along the
line $x=\beta+\xi\alpha$. To construct the corresponding matrix row,
we follow this line through the DD grid. Figure~\ref{fig:dd-coordinate-transformations}
illustrates the two changes of variables that determine how the grid
samples the line. We write $D$ for the DD in a given parton channel
and suppress the fixed arguments $t$ and $\mu_0$. We construct the Radon contribution to $H$; the independent $D$-term is treated separately in Sec.~\ref{sec:grids}.

At fixed $\beta$, the DD has support over
$-(1-|\beta|)\leq\alpha\leq1-|\beta|$. This interval shrinks to a
point as $|\beta|\to1$, as seen in the left panel of
Fig.~\ref{fig:dd-coordinate-transformations}. We first rescale
$\alpha$ by the half-width of this interval,
\begin{equation}
  \alpha=(1-|\beta|)s,\qquad -1\leq s\leq1 .
  \label{eq:dd-sbeta-coordinates}
\end{equation}
The middle panel shows the resulting rectangular domain. A fixed set
of $s$ nodes now spans the full allowed $\alpha$ interval at every
interior $\beta$. This rescaling gives the first factor in the
integration measure, $d\alpha\,d\beta=(1-|\beta|)\,ds\,d\beta$.

The DD in the middle panel still varies rapidly near $\beta=0$.
To resolve this region on a uniform grid in a new coordinate $u$,
we make the second change of variables,
\begin{equation}
  \beta(u)=\beta_0\sinh u,\qquad
  |u|\leq u_{\max}=\operatorname{arsinh}(1/\beta_0).
  \label{eq:dd-su-coordinates}
\end{equation}
The local spacing in $\beta$ is set by
$d\beta/du=\beta_0\cosh u=\sqrt{\beta_0^2+\beta^2}$.
Near the origin a step $\Delta u$ thus gives
$\Delta\beta\simeq\beta_0\Delta u$, while at $|\beta|\gg\beta_0$ it
gives approximately constant relative spacing in $|\beta|$. The
numerical grids use $\beta_0=10^{-4}$.

Combining the two changes gives $d\alpha\,d\beta=J(u)\,ds\,du$.
Writing $\beta=\beta(u)$, we absorb the Jacobian into the DD stored
on the grid,
\begin{align}
  J(u) &= (1-|\beta|)\,\beta_0\cosh u, \nonumber\\
  \widetilde D(s,u)
    &= J(u)\,D\bigl((1-|\beta|)s,\beta\bigr).
  \label{eq:dd-transformed-distribution}
\end{align}
This is the quantity shown in the right panel of
Fig.~\ref{fig:dd-coordinate-transformations}. In these coordinates
the Radon transform becomes
\begin{align}
  \mathcal R[D](x,\xi)
    &= \int_{-u_{\max}}^{u_{\max}}\!du
       \int_{-1}^{1}\!ds\,\widetilde D(s,u) \nonumber\\
    &\quad\times\delta\bigl(x-\beta-\xi(1-|\beta|)s\bigr).
  \label{eq:dd-radon-su}
\end{align}

The delta function determines how the original straight line appears
in the new coordinates. At $\xi=0$ it selects the line $\beta=x$.
For $0<\xi<1$, solving $x=\beta+\xi(1-|\beta|)s$ at fixed $s$ gives
\begin{equation}
  \beta_\star(s)=
  \begin{cases}
    (x-\xi s)/(1-\xi s), & x\geq\xi s,\\
    (x-\xi s)/(1+\xi s), & x<\xi s .
  \end{cases}
  \label{eq:dd-contour-beta-branches}
\end{equation}
Both denominators are positive, so the sign of $\beta_\star$ follows
that of $x-\xi s$. The two branches meet at $s=x/\xi$ when this point
lies in $[-1,1]$. Thus for $|x|>\xi$ the
contour stays on one side of $\beta=0$, for $|x|=\xi$ it meets
$\beta=0$ at an endpoint, and for $|x|<\xi$ it crosses from one side
to the other. For the three contours shown at $x=0.2$, the red
contour stays at positive $\beta$, the black contour reaches
$\beta=0$ at $s=1$, and the green contour crosses it at $s=2/3$.

For $\xi>0$, we use $u$ as the integration variable along the contour.
At each $u$ the delta function fixes $s$ to
\begin{equation}
  s_\star(u;x,\xi)=\frac{x-\beta(u)}{\xi[1-|\beta(u)|]} .
  \label{eq:dd-radon-contour-solution}
\end{equation}
The condition $|s_\star|\leq1$ fixes the integration limits. Carrying
out the $s$ integral gives
\begin{equation}
  \mathcal R[D](x,\xi)
    =\int_{|s_\star|\leq1}\!du\,
      \frac{\widetilde D(s_\star,u)}{\xi[1-|\beta(u)|]} .
  \label{eq:dd-radon-contour-integral}
\end{equation}
The denominator comes from the derivative of the delta-function
argument with respect to $s$. In the ERBL region we split the
integral at $u=0$ so that the two sides of $\beta=0$ are sampled
separately.

To form a matrix row, we express each DD value on the contour in
terms of values on the fixed grid. For one parton channel, let
$d_{ab}=\widetilde D(s_a,u_b)$. Local Lagrange interpolation gives
\begin{equation}
  \widetilde D(s,u)\simeq\sum_{a,b}L_a(s)M_b(u)\,d_{ab},
  \label{eq:dd-contour-interpolation}
\end{equation}
where the interpolation in $u$ is performed separately on either
side of the origin. We divide each contour segment into subintervals
and apply Gauss--Legendre quadrature on each. Let $u_k$ and $w_k$
denote the resulting nodes and weights, with the subinterval widths
included in $w_k$. For the row at $(x_i,\xi)$ we then obtain
\begin{equation}
  [\boldsymbol R_H(\xi)]_{i,(a,b)}
    =\sum_k w_k\,
      \frac{L_a\bigl(s_\star(u_k;x_i,\xi)\bigr)M_b(u_k)}
           {\xi[1-|\beta(u_k)|]} .
  \label{eq:dd-gaussian-quadrature}
\end{equation}
Each entry is the weight with which one DD grid value contributes
to the GPD at $(x_i,\xi)$.

Finally, let $\boldsymbol d_H$ collect the independent DD values
at fixed $t$. The matrix $\boldsymbol P_H$ reconstructs the full
grid by reflection. The DDs for the charge-even quark combinations
are even in $\alpha$ and odd in $\beta$, while the gluon DD is even
in both variables. Stacking the rows for the $x_i$ at a given
skewness gives
\begin{equation}
  \boldsymbol H(\xi;\mu_0)
    \simeq \boldsymbol R_H(\xi)\,\boldsymbol P_H\,\boldsymbol d_H .
  \label{eq:dd-radon-dot-product}
\end{equation}
A second skewness selects a different set of contours through the
same DD grid. Its rows therefore act on the same input vector
$\boldsymbol d_H$.

\subsection{Evolution as a linear map}
\label{sec:evolution-linear-map}

The Radon map in Eq.~\eqref{eq:dd-radon-dot-product} gives the GPDs
at the input scale $\mu_0$. To construct the CFF at a scale $Q$, we
first evolve these distributions at the same $\xi$ and $t$. We write
the solution to the evolution equation in terms of the kernel
$U_{ij}$,
\begin{align}
  H_{i/P}(x,\xi,t;Q)
  &= \sum_j \int_{-1}^{1}dy\,
     U_{ij}(x,y,\xi;Q,\mu_0) \nonumber\\
  &\qquad\times H_{j/P}(y,\xi,t;\mu_0).
  \label{eq:single-point-evolution-map}
\end{align}
Here $U_{ij}$ gives the contribution of the input distribution $j$
at $y$ to the evolved distribution $i$ at $x$. At $Q=\mu_0$ it
reduces to $\delta_{ij}\delta(x-y)$. We suppress the fixed argument
$t$ below.

To obtain the discrete evolution operator, we represent each input
distribution by its values on the evolution grid in $x$. Let
$L_b(y;\xi)$ be the interpolation function that equals one at the
node $x_b$ and zero at the other nodes. On this grid,
\begin{equation}
  H_{j/P}(y,\xi;\mu)
  \simeq \sum_b L_b(y;\xi)\,H_{j/P}(x_b,\xi;\mu).
\end{equation}
Substituting this expression into the evolution equation and
evaluating at $x_a$ gives the leading-order kernel matrix
\begin{equation}
  [\boldsymbol K^{(0)}(\xi)]_{(i,a),(j,b)}
  = \int_{-1}^{1}dy\,
    K^{(0)}_{ij}(x_a,y,\xi)\,L_b(y;\xi).
  \label{eq:discrete-evolution-kernel}
\end{equation}
The plus distributions and local terms in $K^{(0)}_{ij}$ act on
the same interpolation function. For a non-singlet combination,
one matrix acts on the $x$ nodes. For the singlet and gluon, the
four kernels in the coupled evolution equation give four such
blocks. The off-diagonal blocks allow the input gluon to contribute
to the evolved singlet and the input singlet to the evolved gluon.

The discrete evolution matrix $\boldsymbol U$ obeys the same
evolution equation as each GPD vector, with the identity as its
initial condition. At fixed $\xi$, this gives
\begin{align}
  \frac{d\boldsymbol U(\xi;\mu,\mu_1)}{d\ln\mu^2}
  &= \frac{\alpha_s(\mu)}{2\pi}\,
     \boldsymbol K^{(0)}(\xi)\,\boldsymbol U(\xi;\mu,\mu_1),
  \nonumber\\
  \boldsymbol U(\xi;\mu_1,\mu_1)&=\boldsymbol 1 .
  \label{eq:evolution-matrix-initial-value}
\end{align}
For a fixed number of active flavors, $\boldsymbol K^{(0)}$ is
independent of $\mu$. Only the running coupling varies along the
integration interval, so the solution is the matrix exponential
\begin{equation}
  \boldsymbol U(\xi;\mu_2,\mu_1)
  = \exp\!\left[
    \boldsymbol K^{(0)}(\xi)
    \int_{\mu_1^2}^{\mu_2^2}\frac{d\lambda^2}{\lambda^2}\,
    \frac{\alpha_s(\lambda)}{2\pi}
  \right].
  \label{eq:lo-evolution-matrix}
\end{equation}

We compute the evolution matrices with
\texttt{tiktaalik}~\cite{Freese:2024ypk}. The scale integration uses
a fourth-order Runge--Kutta method in $\ln\mu^2$. Each step is
linear in the GPD values at the beginning of the step. Denoting
the step from $\mu_r$ to $\mu_{r+1}$ by $\boldsymbol S_r$, the
matrix for a sequence of $N$ steps is therefore
\begin{equation}
  \boldsymbol U(\xi;\mu_N,\mu_0)
  \simeq \boldsymbol S_{N-1}\cdots\boldsymbol S_1\boldsymbol S_0 .
\end{equation}
Each column of this product is the evolved distribution for a unit
input at one $x$ node in one parton channel. The same matrix can
therefore be applied to any GPD on the input grid.

The scale grid includes the bottom threshold. For $Q>m_b$, we
evolve to $m_b$ with four active flavors, match the distributions
there, and continue to $Q$ with five. The matrices for the second
interval act on the matched distributions at $m_b$.

Finally, we express the evolved distributions in the parton basis
used for the CFFs. Let $\boldsymbol U_i$ denote the rows giving
parton species $i$, including the transformations to and from the
singlet and non-singlet combinations. The GPD values for this
species at the final scale are then
\begin{equation}
  \boldsymbol H_{i/P}(\xi;Q)
  \simeq \boldsymbol U_i(\xi;Q,\mu_0)\,
          \boldsymbol H(\xi;\mu_0).
  \label{eq:multiple-point-evolution-map}
\end{equation}
At a given $\xi$, the CFFs at different scales thus involve
different linear combinations of the same input GPD values.

\subsection{Mapping GPDs to the Compton form factor}
\label{sec:cff-linear-map}

The evolution map gives the quark GPDs at the scale $Q$. For a
nucleon target $N$, the leading-order coefficient function selects
the charge-even combination
$H^{(+)}_{q/N}(x,\xi,t;Q)
=H_{q/N}(x,\xi,t;Q)-H_{q/N}(-x,\xi,t;Q)$.
Setting $\mu=Q$ and separating the pole contribution from the
principal value gives
\begin{align}
  \operatorname{Re}\mathcal H_N(\xi,t,Q)
    &=\sum_q e_q^2\,\operatorname{PV}\!\int_{-1}^{1}dx\,
       \frac{H^{(+)}_{q/N}(x,\xi,t;Q)}{\xi-x},
    \nonumber\\
  \operatorname{Im}\mathcal H_N(\xi,t,Q)
    &=\pi\sum_q e_q^2\,H^{(+)}_{q/N}(\xi,\xi,t;Q).
  \label{eq:cff-real-imaginary-parts}
\end{align}
The sum runs over the active quark flavors. The gluon contributes
through its mixing with the quark singlet under evolution.

Proton and neutron measurements apply these two projections to
different flavor combinations. At the input scale, where the charm
and bottom distributions vanish, write $u$, $d$, and $s$ for the
charge-even quark GPDs in the proton. Isospin symmetry interchanges
$u$ and $d$ in the neutron, so the combinations entering
Eq.~\eqref{eq:cff-real-imaginary-parts} are
\begin{align}
  \sum_q e_q^2 H^{(+)}_{q/P} &= (4u+d+s)/9, \nonumber\\
  \sum_q e_q^2 H^{(+)}_{q/n} &= (u+4d+s)/9.
  \label{eq:cff-target-flavor-weights}
\end{align}
Their difference is $(u-d)/3=H_{T_3/P}/3$. Thus
$\operatorname{Im}(\mathcal H_p-\mathcal H_n)$ determines
$\pi H_{T_3/P}(\xi,\xi,t;\mu_0)/3$ point by point at the sampled
skewness values, while $\operatorname{Re}(\mathcal H_p-\mathcal H_n)$
constrains a principal-value integral of the same distribution over
$x$. The proton--neutron sum probes $[5(u+d)+2s]/9$. With
$H_{\Sigma/P}=u+d+s$ and $H_{T_8/P}=u+d-2s$ at $\mu_0$, this is
$(4H_{\Sigma/P}+H_{T_8/P})/9$. Both parts of the isoscalar CFF
therefore probe a single flavor combination at the input scale.

On the evolution grid, each part of the CFF defines a real row.
Let $L_b^{\rm CFF}(x;\xi)$ be the interpolation weight for the GPD
value at node $x_b$ in the hard convolution, and let $b_\xi$ label
the node at $x=\xi$. The entries of the complex hard row for quark
flavor $q$ are
\begin{align}
  \operatorname{Re}[\boldsymbol h_{V,q}]_b
    &= e_q^2\,\operatorname{PV}\!\int_{-1}^{1}dx\,
       \frac{L_b^{\rm CFF}(x;\xi)}{\xi-x},\nonumber\\
  \operatorname{Im}[\boldsymbol h_{V,q}]_b
    &= \pi e_q^2\,\delta_{b,b_\xi}.
  \label{eq:cff-hard-vector-products}
\end{align}
For the real row we subtract the value of the interpolation function
at the pole before quadrature and integrate the subtracted constant
analytically. The imaginary row reads the crossover value directly
from the grid.

For the proton, composing the hard rows with the evolution and
Radon maps gives
\begin{align}
  \boldsymbol h_{\mathrm{eff},p}^{T}(\xi,Q;\mu_0)
    &= \sum_q \boldsymbol h_{V,q}^{T}(\xi)\,
       \boldsymbol U_q(\xi;Q,\mu_0)\,
       \boldsymbol R_H(\xi)\boldsymbol P_H ,
    \nn \\
  \mathcal H_p(\xi,t,Q)
    &\simeq \boldsymbol h_{\mathrm{eff},p}^{T}(\xi,Q;\mu_0)\,
             \boldsymbol d_H(t).
    \label{eq:cff-effective-hard-vector-product}
\end{align}
The neutron row follows by interchanging the evolved up- and
down-quark contributions. For direct GPD parameters, the
interpolation from the input grid to the evolution grid replaces the
Radon map, with the corresponding parity projection. At $Q=\mu_0$
the evolution operator reduces to the identity.

Each measured $(\xi,Q)$ thus supplies four real rows, one for each
part of the proton and neutron CFFs. Stacking these rows gives the
measurement matrix $\boldsymbol M$. A nonzero deformation of the input
parameters $\delta\boldsymbol\theta$ leaves all sampled CFFs
unchanged if it satisfies
\begin{equation}
  \boldsymbol M\,\delta\boldsymbol\theta=\boldsymbol 0 .
  \label{eq:shadow-cff-matrix-constraint}
\end{equation}

\section{Numerical methods}
\label{sec:Numerical}

Section~\ref{sec:linear-map} expressed the response of the sampled CFFs
to a change in the input GPDs through the measurement matrix
$\boldsymbol M$. Here we compute this matrix and assess how reliably
it distinguishes GPD deformations of a given size. 

Applying the same contour quadrature to the continuous DD, without the
grid, reproduces the reference to $10^{-13}$ or better. With the sampled
DD, the median relative difference is $4\times10^{-5}$, and 90\% of the
points lie below $2\times10^{-3}$. The interpolation of the DD therefore
sets the error. The refinements used in the error analysis are given in
Sec.~\ref{sec:determined-directions}.

\subsection{Parameter grids and interpolation}
\label{sec:grids}

For the DD representation, the input parameters specify the
Jacobian-weighted distributions $\widetilde D_{f/P}$ introduced in
Sec.~\ref{sec:dd-linear-map}. We use $\beta_0=10^{-4}$ and place
the nodes at the midpoints of a uniform $N_s\times N_u$
grid in $(s,u)$,
\begin{align}
  s_a &= -1+\frac{2a-1}{N_s},
    & a &= 1,\ldots,N_s, \notag\\
  u_b &= u_{\max}\!\left(-1+\frac{2b-1}{N_u}\right),
    & b &= 1,\ldots,N_u.
  \label{eq:dd-nodes}
\end{align}
The outermost
midpoints lie inside the support. We take $N_u$ even so that
$u=0$, corresponding to $\beta=0$, lies between the two central
nodes.

To evaluate a DD along a Radon contour, we interpolate
$\widetilde D_{f/P}$ using four neighboring nodes in each
coordinate. This gives a local cubic Lagrange interpolant in
$s$ and $u$. Near $s=\pm1$ we use one-sided stencils. In $u$
we interpolate the positive and negative halves separately, so
the interpolant can accommodate different limits as
$\beta\to0^+$ and $\beta\to0^-$. At $u=\pm u_{\max}$ we
supplement the midpoint grid with boundary nodes fixed to
$\widetilde D_{f/P}=0$.

The reflection symmetries leave one quadrant of the DD grid
independent. The matrix $\boldsymbol{P}_H$ reconstructs the other
three quadrants with the appropriate signs for each parton channel.
We use orthonormal symmetry patterns to express the $N_s N_u/4$
independent coefficients per distribution. The $64\times64$ and
$128\times128$ grids therefore contain 1024 and 4096 coefficients
per distribution, respectively. These runs use the Radon contribution alone,
with the independent $D$-term set to zero.

For the direct GPD representation, we use $N_x=161$ nodes at each
of the 311 skewness values. At each $\xi_k$, the nodes are given
by the coordinate $x(\eta,\xi_k)$ of
Eq.~\eqref{eq:input-gpd-grid-coordinate} and include $x=0$,
$x=\pm\xi_k$, and $x=\pm1$. Between nodes we use four-point
Lagrange interpolation in $\eta$. We construct the interpolant
separately on $[-1,-\xi_k]$, $[-\xi_k,\xi_k]$, and $[\xi_k,1]$.
Adjacent regions share the GPD value at the crossover, while
their one-sided derivatives can differ.

At each $\xi_k$, the charge-even quark distributions are odd in
$x$, so the 80 values at positive $x$ are independent and the
value at $x=0$ vanishes. The gluon distribution is even in $x$
and has one additional free value at $x=0$. Across all 311
skewness values, this gives $24\,880$ input parameters per quark
distribution and $25\,191$ for the gluon before the numerical
stability test. The value at $x=1$ is a free parameter in the
direct representation and fixes the value at $x=-1$ by parity.
In the DD representation the Radon contour shrinks to a point at
either endpoint, so both endpoint values vanish.

These counts specify the input spaces before the numerical
accuracy tests of Sec.~\ref{sec:svd-errors}. For a given
representation and resolution, we keep the full parameter grid
fixed as we vary the number of measured skewness values. Adding a
measured $\xi_k$ adds rows to $\boldsymbol{M}$. In the direct
representation those rows act on the parameters already assigned
to $\xi_k$. In the DD representation they sample additional
contours through the same DD grid.

For calculations that include an independent $D$-term, we
parameterize $D(z)$ on a separate grid in $z=x/\xi$. Its 64
independent parameters are the values $D(z_j)$ at $z_j=j/65$,
with $j=1,\ldots,64$. Oddness fixes $D(-z_j)=-D(z_j)$, and we
impose $D(0)=D(\pm1)=0$. We interpolate between these nodes
with a cubic spline using not-a-knot boundary conditions. At
the input scale, the $D$-term contributes $w_qD(x/\xi)$ to
each charge-even quark GPD in the region $|x|<\xi$, with
$w_u=w_d=w_s=1/3$ and $w_c=w_b=0$. The same 64 parameters enter at
every skewness. For calculations that retain only the Radon
contribution, we set $D(z)=0$.

\subsection{Numerical evaluation of the Radon transform}
\label{sec:radon-numerical}

At fixed $\xi>0$, we evaluate the contour integral in
Eq.~\eqref{eq:dd-radon-contour-integral} by Gauss--Legendre
quadrature in $u$. For $|x|<\xi$, the contour crosses $\beta=0$,
and we integrate the segments on either side of $u=0$ separately.
For $\xi\leq |x|<1$, a single segment suffices. In particular, at
$|x|=\xi$ the contour reaches $u=0$ at an endpoint. We divide each
segment into $n_{\rm chunk}=64$ equal intervals in $u$ and use
$n_{\rm GL}=16$ Gauss--Legendre points per interval. This gives
1024 quadrature points per segment.

The quadrature points generally fall between the DD grid nodes.
At each point $u_k$, we evaluate the Jacobian-weighted DD at
$s_k=s_\star(u_k;x,\xi)$ by cubic Lagrange interpolation in both
coordinates. The value at $(s_a,u_b)$ enters with weight
$L_a(s_k)M_b(u_k)$, with all four $u$ nodes chosen on the same
side of $\beta=0$ as $u_k$. Multiplying these weights by
$w_k/\{\xi[1-|\beta(u_k)|]\}$ and summing over $k$ gives the
Radon row in Eq.~\eqref{eq:dd-gaussian-quadrature}. Here $w_k$
includes the half-width of the subinterval containing $u_k$.

We construct a row of $\boldsymbol R_H(\xi)$ at each point where
the calculation requires an input GPD. For evolution, these are the
$x$ nodes at the chosen skewness. We also construct rows at the
quadrature points used to measure the size of a GPD deformation and
at the points displayed in the shadow maps. Each of these evaluations
therefore samples the same underlying DD directly.

To test the numerical transform, we use the model DD
\begin{equation}
  D_{\rm mod}(\alpha,\beta)
  = \frac{3}{4}\,\operatorname{sgn}(\beta)\,
    \frac{(1-|\beta|)^2-\alpha^2}
         {(\beta_{\rm sat}^2+\beta^2)^{13/20}},
  \label{eq:radon-test-dd}
\end{equation}
on $|\alpha|+|\beta|\leq1$, with $\beta_{\rm sat}=10^{-5}$.
The distribution changes sign at $\beta=0$ and varies rapidly
near the origin. It therefore tests the interpolation on both
sides of the point where an ERBL contour is split. In the forward
limit the contour fixes $\beta=x$, and integration over $\alpha$
gives
\begin{equation}
  H_{\rm mod}(x,0)
  = \operatorname{sgn}(x)\,
    \frac{(1-|x|)^3}{(\beta_{\rm sat}^2+x^2)^{13/20}}.
  \label{eq:radon-test-forward}
\end{equation}

\begin{figure*}[t]
  \centering
  \includegraphics[width=0.49\textwidth]{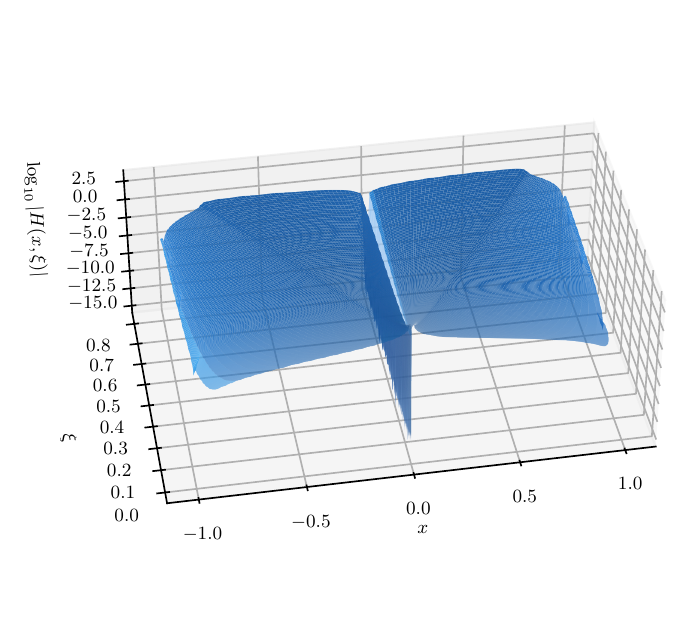}\hfill
  \includegraphics[width=0.49\textwidth]{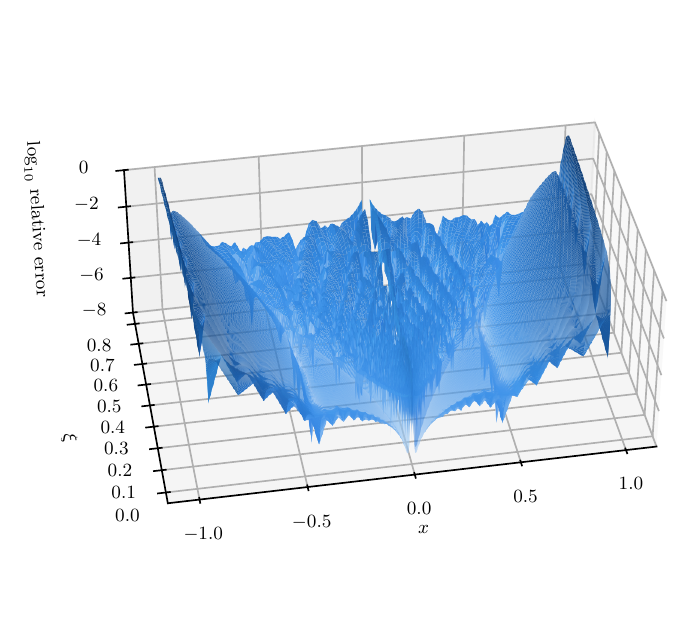}
  \caption{Validation of the numerical Radon transform for the model
  DD of Eq.~\eqref{eq:radon-test-dd}. The left panel shows
  $\log_{10}|H(x,\xi)|$ obtained by applying the Radon rows of
  Eq.~\eqref{eq:dd-gaussian-quadrature} on the $128\times128$ DD
  grid. The right panel shows
  $\log_{10}\!\left(|H-H_{\rm ref}|/|H_{\rm ref}|\right)$, where
  $H_{\rm ref}$ is obtained by adaptive quadrature of the continuous
  DD. Both panels use the 161 $x$ nodes of
  Eq.~\eqref{eq:input-gpd-grid-coordinate} at each of the 311
  skewness values. The relative difference is clipped to
  $[10^{-8},1]$ for display and omitted at $x=0$ and $x=\pm1$,
  where the GPD vanishes.}
  \label{fig:radon-validation}
\end{figure*}

At finite $\xi$, we sample the Jacobian-weighted model DD on the
midpoint grid and apply the Radon rows to these values. For
comparison, we use adaptive quadrature to integrate the continuous
model DD at the same $(x,\xi)$. Figure~\ref{fig:radon-validation}
shows the resulting GPD and its relative difference from the
adaptive result. The relative difference grows near $|x|=1$,
where the GPD approaches zero. The comparison tests both the
interpolation of the sampled DD and the integration along the
contour.

To estimate these two sources of error separately, we first vary the
number of interpolation nodes in each coordinate at fixed quadrature.
We then hold the interpolation fixed and vary $n_{\rm chunk}$ and
$n_{\rm GL}$ in turn. In each case the DD grid is held fixed, so the
change in the Radon rows can be evaluated on the same input
parameters. Section~\ref{sec:svd-errors} gives the refinements used
in the error analysis.

\subsection{Numerical evolution and the CFFs}
\label{sec:evolution-cff-numerical}

To construct the evolution matrices with
\texttt{tiktaalik}~\cite{Freese:2024ypk}, we specify both the
skewness grid and the grid in $x$. We use the sampled skewness
values $\{\xi_k\}$ and, at each $\xi_k$, an evolution grid of
$N_x^{\rm ev}=161$ nodes $x_j(\xi_k)$ defined by
Eq.~\eqref{eq:input-gpd-grid-coordinate}.

The scale grid starts at $\mu_0^2=m_c^2$ and contains each
sampled $Q^2$ and the bottom threshold
$m_b^2=17.47~\mathrm{GeV}^2$. Between consecutive scales we
take $N_{\rm step}=8$ fourth-order Runge--Kutta steps of equal
size in $\ln\mu^2$. At both LO and NLO we use the two-loop
running coupling implemented in \texttt{tiktaalik}, with
$\alpha_s(M_Z)=0.118$ and continuous matching at the
heavy-flavor thresholds.

At $\mu=Q$, we evaluate the real part of the LO CFF by
subtracting the GPD at the crossover point before quadrature.
Suppressing the fixed arguments $t$ and $Q$, we integrate the
subtracted constant analytically to obtain
\begin{align}
  \operatorname{PV}\!\int_{-1}^{1} & dx\,
  \frac{H^{(+)}_{q/P}(x,\xi)}{\xi-x}
  = H^{(+)}_{q/P}(\xi,\xi)\ln\frac{1+\xi}{1-\xi} 
  \nn \\
  & + \int_{-1}^{1} dx\,
    \frac{H^{(+)}_{q/P}(x,\xi)-H^{(+)}_{q/P}(\xi,\xi)}{\xi-x}.
  \label{eq:pv-subtraction}
\end{align}

We split the integral on the right-hand side at $x=-\xi,0,\xi$.
On each of the four intervals we integrate in
$\tau=\sqrt{|x-x_c|}$, where $x_c$ is the crossover endpoint
of that interval. We divide the interval in $\tau$ into
$h_{\rm chunk}=8$ equal parts and use $h_{\rm GL}=16$
Gauss--Legendre points per part. At each quadrature point we
interpolate the GPD in $\eta$ using four nodes from the same
ERBL or DGLAP region.

The crossover value is available directly on the evolution grid.
After multiplication by $e_q^2$, the coefficients of the grid
values in Eq.~\eqref{eq:pv-subtraction} give the real part of
the LO hard row $\boldsymbol h_{V,q}^{(0)T}$. Its imaginary
part has a single nonzero entry, $\pi e_q^2$, at $x=\xi$.

In the NLO calculations we use NLO evolution and include the
quark and gluon coefficient functions at the same order. We
retain the LO quark row constructed above. For the $C^{(1)}$
contributions, \texttt{tiktaalik} performs the convolutions
with its own quadrature and returns the resulting complex rows
on the evolution grid. With $a_s(Q)=\alpha_s(Q)/(4\pi)$, the
proton CFF is
\begin{align}
  \mathcal H_P^{\rm NLO}
    &\simeq \sum_q
      \bigl[\boldsymbol h_{V,q}^{(0)T}
       +a_s(Q)\,\boldsymbol h_{V,q}^{(1)T}\bigr]\,
       \boldsymbol H^{(+)}_{q/P} \nonumber\\
    &\quad +a_s(Q)\biggl(\sum_q e_q^2\biggr)
       \boldsymbol h_{V,g}^{(1)T}\boldsymbol H_{g/P}.
  \label{eq:cff-nlo-numerical}
\end{align}
The GPD vectors are evaluated at $(\xi,Q)$, and both sums run
over the active quark flavors. The quark rows include $e_q^2$,
while the gluon charge factor is written explicitly. The NLO
coefficients contribute to both parts of the CFF, so the
imaginary part also samples GPD values away from the crossover.

When the input includes an independent $D$-term, we impose the
subtraction-constant form of its contribution at each scale.
For each $D$-term parameter, we replace the real entries of its
column by their mean over the sampled $\xi$ values at fixed
target and $Q^2$, and set the imaginary entries to zero. Since
$w_u=w_d$, the proton and neutron receive the same contribution,
which therefore enters only the isoscalar block.

Stacking the real and imaginary rows for the proton and neutron
gives the measurement matrix $\boldsymbol M$. For $N_\xi$
skewness values and $N_{Q^2}$ scales, it has $4N_\xi N_{Q^2}$
rows. The sample with 311 skewness values and 16 scales gives
$19\,904$ rows. Taking the normalized proton--neutron sum and
difference gives $9\,952$ rows in each of the isoscalar and
isovector blocks. Restricting the sample to $Q=\mu_0$ leaves
622 rows per block.

\subsection{Normalizing GPD deformations}
\label{sec:svd-errors}

Suppose that an input GPD $H$ reproduces the measured CFFs and
that $\delta H$ is a nonzero shadow deformation. By linearity,
$H+\lambda\,\delta H$ gives the same CFFs for any real
$\lambda$. A single shadow direction thus gives an infinite
family of GPDs compatible with the data, with no bound from the
CFFs on the amplitude of the deformation.

To compare these directions, we fix the overall size of each
deformation and examine how it changes the GPD in each channel
and across the $(x,\xi)$ plane. We use the same normalization
for the directions constrained by the CFFs, so that their
contribution to a given channel can be compared with that of the
shadow directions. Both the DD and direct GPD parameterizations
give the change $\delta H_{f/P}(x,\xi;\mu_0)$ in the input GPD.
We therefore define the norm in terms of this change.

A natural starting point is the integral of $(\delta H)^2$ over
the $(x,\xi)$ plane. Consider, however, a deformation concentrated
along $x=\xi$, with height $h$ and width $w$ in $x$. For a fixed
range of skewness, its norm scales as $h\sqrt{w}$. The LO
imaginary part samples the height of the deformation at the
crossover, so its response remains of order $h$ as the width
decreases. The response per unit norm therefore grows as
$1/\sqrt{w}$. The real part is also sensitive to narrow
deformations near the crossover through its principal-value
kernel $1/(\xi-x)$. A similar issue arises in skewness. A
deformation confined to a narrow interval around a measured
$\xi$ can produce a finite CFF response there even as its
integrated size decreases. With this choice of norm, refining
the grid would allow increasingly narrow deformations to appear
among the directions to which the CFFs are most sensitive.

We therefore measure both the magnitude of a GPD deformation
and how rapidly it varies in $x$ and $\xi$. To express this
measure in terms of the input parameters, consider first changing
a single parameter $\theta_i$ by one unit. Denote the resulting
change in the input GPD of flavor $f$ by $B_{fi}(x,\xi)$.
Since the input GPDs depend linearly on the parameters, a general
parameter change produces the deformation
\begin{equation}
  \delta H_{f/P}(x,\xi;\mu_0)
  = \sum_i B_{fi}(x,\xi)\,\delta\theta_i\,,
\end{equation}
where we have used the short-hand 
\begin{align}
    B_{fi}(x,\xi) = \frac{\partial}{\partial \theta_i} \delta H_{f/P}(x,\xi;\mu_0)
\end{align}

We define the squared norm of this deformation by
\begin{equation}
  \left |\delta H\right |^2
  = \delta\boldsymbol\theta^T\boldsymbol G\,
    \delta\boldsymbol\theta .
  \label{eq:norm}
\end{equation}
Each entry $G_{ij}$ measures the overlap of the GPD changes
produced by parameters $\theta_i$ and $\theta_j$, including
their variation in $x$ and $\xi$. Suppressing the arguments
$(x,\xi)$ of the functions $B_{fi}$, we have
\begin{align}
  G_{ij}
  &= \sum_f \int_{-1}^{1} dx \int d\ln\xi\,
     \biggl[
       B_{fi} B_{fj}
       + \ell^2
         (\partial_x B_{fi})(\partial_x B_{fj})
       \nonumber\\
  &\qquad
       + c_\xi^2
         (\partial_{\ln\xi} B_{fi})
         (\partial_{\ln\xi} B_{fj})
     \biggr] .
  \label{eq:gram}
\end{align}
Here the $x$ derivative is taken at fixed $\xi$, and the
$\ln\xi$ derivative is taken at fixed $x/\xi$.
The first term measures the magnitude of the deformation over
the full grid. In the sum over flavors, a deformation of the same size and
shape contributes equally whether it occurs in the up, down,
strange, or gluon distribution. We integrate over skewness
using $d\ln\xi=d\xi/\xi$. Thus a deformation of constant
magnitude contributes equally over $0.02<\xi<0.04$ and
$0.2<\xi<0.4$, since $\xi$ doubles in both intervals. The second term measures variation in $x$ at fixed $\xi$. For
the deformation considered above, this term contributes an amount
of order $h^2\ell^2/w$ to the squared norm. A peak of fixed
height thus contributes more as it narrows. We choose
$\ell=0.2\max(\xi,|x|)$ so that the scale used to measure this
variation is proportional to $\xi$ in the ERBL region and to
$|x|$ in the DGLAP regions. We evaluate the $x$ derivative
separately in each region to allow for the change in slope at
$x=\pm\xi$. The third term measures variation with skewness, with
$c_\xi=0.2$. We take this derivative at fixed $x/\xi$ so that
it follows the crossover as $\xi$ changes. On the ray $x/\xi=1$,
for example, it measures how the crossover value
$\delta H_{f/P}(\xi,\xi)$ changes from one skewness to the next.
The same prescription follows the negative crossover on
$x/\xi=-1$ and keeps points inside each ERBL or DGLAP region
within that region.

\subsection{Determined directions}
\label{sec:determined-directions}

Each row of $\boldsymbol M$ gives the response of one sampled CFF
component to a change in the input parameters. Several measurements
can constrain the same combination of parameters. Two proportional
rows, for example, supply only one independent constraint. The
singular-value decomposition (SVD) identifies these independent
combinations and orders them by the size of their CFF response.
Among input GPD deformations of unit norm, the first singular
direction produces the largest response. Each successive direction
produces the largest response among deformations orthogonal to the
preceding ones in the norm of Eq.~\eqref{eq:norm}.

Before applying the SVD, we identify the parameter combinations
for which the input GPD can be computed reliably. Consider
increasing one DD grid value and decreasing a neighboring one.
Their contributions to the Radon integral can nearly cancel.
In that case, even a small change in the quadrature can appreciably
change the GPD deformation that remains. We test for this
sensitivity by holding the parameter change fixed and comparing
the GPDs obtained with the default and refined settings.

We first diagonalize the metric $\boldsymbol G$ and discard
eigenvectors with eigenvalues below $10^{-14}$ times the largest
eigenvalue. These parameter combinations produce GPD deformations
of nearly zero norm. We normalize the remaining directions to
unit GPD norm and form a quadratic estimate of the changes in the
GPD and its norm under refinement. The eigenvectors of this error
matrix give an orthonormal set of candidate directions. For
candidate $j$, let $\delta H_j$ denote its unit-norm deformation
and $\delta H_j^{(r)}$ the deformation obtained from the same
parameters after refining setting $r$. We estimate its relative
error by
\begin{equation}
  e_j =
  \sum_r \left |\delta H_j^{(r)}-\delta H_j\right |
  + \left|\,\left |\delta H_j\right |_{\rm ref}-1\,\right| .
  \label{eq:keep-error}
\end{equation}
For a DD input, we refine the DD interpolation, the number of
Radon subintervals, and the quadrature on each subinterval, one
setting at a time. For a direct GPD input, we refine the GPD
interpolation. In the last term, we evaluate the norm of the
original deformation with twice as many quadrature intervals.

We retain a direction if its estimated error is less than one
third of its size. Since each candidate has unit norm, this
condition reads $e_j<1/3$. On the $128\times128$ DD grid,
$1\,204$ of the $4\,096$ directions per quark distribution pass
this test. On the direct GPD grid with 161 nodes at each of
311 skewness values, about $96\%$ of the input directions pass.
When an independent $D$-term is included, we first subtract the
part of its GPD deformation spanned by the retained DD directions
and apply the same test to the remainder.

The retained parameter vectors form the columns of
$\boldsymbol T$. Their GPD deformations are orthonormal, so
$\boldsymbol T^T\boldsymbol G\boldsymbol T=\boldsymbol 1$.
Each column of $\boldsymbol M\boldsymbol T$ therefore gives the
CFF response to one retained deformation. The proton--neutron
difference selects $u-d$, which evolves independently of the
isoscalar distributions. We perform the SVD separately in the
isovector and isoscalar blocks. Within each block, we scale each
nonzero row of $\boldsymbol M\boldsymbol T$ to unit length and
decompose the resulting matrix,
\begin{equation}
  \boldsymbol A
  = \boldsymbol U\,\boldsymbol\Sigma\,\boldsymbol V^T .
  \label{eq:cff-singular-directions}
\end{equation}
The right singular vector $\boldsymbol v_k$ specifies a change
$\boldsymbol T\boldsymbol v_k$ in the input parameters. The
corresponding GPD deformation has unit norm, and its singular
value $\sigma_k=|\boldsymbol A\boldsymbol v_k|_2$ gives the
magnitude of its response in the row-normalized CFFs. A direction
with zero response is a shadow direction.

In the exact calculation, we treat the computed measurement
matrix as exact. The number of determined directions in each
isospin block is then the numerical rank of that block in
double precision.

We next account for the numerical accuracy of the CFF response.
For each singular direction $k$, we hold the input deformation
$\boldsymbol T\boldsymbol v_k$ fixed and recompute its CFFs
while refining one setting at a time. In the evolution, we
increase the number of $x$ nodes from 161 to 321 and the number
of steps per scale interval from 8 to 16. In the LO quark
convolution, we increase the interpolation stencil from four
to six nodes, the number of subintervals in each piece of the
principal-value integral from 8 to 16, and the number of
Gauss--Legendre points per subinterval from 16 to 32.

Let $\boldsymbol A^{(s)}$ denote the matrix obtained under
refinement $s$, using the same input basis and row normalization
as $\boldsymbol A$. The change in the CFF response is then
$(\boldsymbol A^{(s)}-\boldsymbol A)\boldsymbol v_k$. We sum
the magnitudes of these changes to estimate the numerical
error for direction $k$,
\begin{equation}
  \epsilon_k =
  \sum_s
  \left |(\boldsymbol A^{(s)}-\boldsymbol A)
          \boldsymbol v_k \right |_2 .
  \label{eq:cff-direction-error}
\end{equation}

Within each isospin block, we test the directions in order of
decreasing singular value, starting with $\sigma_1$. We count
successive directions as determined for as long as their CFF
response exceeds three times its estimated numerical error,
\begin{equation}
  \sigma_k > 3\epsilon_k .
  \label{eq:cff-determined}
\end{equation}
The count ends at the first direction that fails this test.

\subsection{Fixed GPD fractions}
\label{sec:shadow-maps}

The number of determined directions tells us how many independent
combinations of the input parameters the CFFs constrain. To locate
these constraints in a given GPD, we examine the change that each
direction produces in the channel value at $(x,\xi)$. Comparing
the changes from the determined directions with those from the
full retained input space gives a local measure of how much of
the GPD is fixed.

Let $\delta H_{c,k}(x,\xi)$ denote the change in channel $c$ at
$\mu_0$ produced by the parameter change
$\boldsymbol T\boldsymbol v_k$. Each such deformation has unit
norm in Eq.~\eqref{eq:norm}. We evaluate it on the same grid for
both input representations, using the Radon transform for DD
parameters and interpolation for direct GPD values. We then form
the channel of interest. At $\mu_0$, $T_3=u-d$ belongs to the
isovector block, while $\Sigma=u+d+s$, $T_8=u+d-2s$, and the
gluon belong to the isoscalar block. Here $u$, $d$, and $s$
denote the charge-even quark distributions. When we include an
independent $D$-term, its retained contribution enters the
singlet deformation.

Let $K$ be the number of determined directions in the isospin
block containing channel $c$. In the exact calculation, $K$ is then the numerical rank of that block in double precision, i.e., the number of singular values with $\sigma_k>\sigma_1\max(N_{\rm rows},N_{\rm cols})\,\epsilon_{\rm mach}$, where $\epsilon_{\rm mach}\simeq2.2\times10^{-16}$.. When we
include numerical errors, we count the leading directions in
order of decreasing singular value and stop at the first
failure of $\sigma_k>3\epsilon_k$, as described in
Sec.~\ref{sec:determined-directions}. At each $(x,\xi)$, we
define the total and determined contributions by
\begin{align}
  \mathcal T_c(x,\xi)
  &= \sum_{\text{all }k} \bigl|\delta H_{c,k}(x,\xi)\bigr|^2 ,
  \nonumber\\
  \mathcal C_c(x,\xi)
  &= \sum_{k=1}^{K} \bigl|\delta H_{c,k}(x,\xi)\bigr|^2 .
  \label{eq:total-captured}
\end{align}
The first sum runs over a complete orthonormal basis of the
retained input space, including directions with zero CFF
response. For a given input representation, this total is the
same in both treatments of numerical precision. The second sum
contains the directions determined at the precision under
consideration.

Wherever $\mathcal T_c(x,\xi)>0$, the local fixed fraction is
\begin{equation}
  f_c(x,\xi)
  = \frac{\mathcal C_c(x,\xi)}{\mathcal T_c(x,\xi)} .
  \label{eq:local-fixed-fraction}
\end{equation}
If $f_c=1$, every retained deformation that changes the channel
value there has its entire contribution to that value in the
determined directions. If $f_c=0$, none of the determined
directions changes that value. The complement $1-f_c$ measures
the contribution from the remaining directions. When numerical
errors are included, these can include deformations with a
nonzero CFF response.

We evaluate the maps at 32 skewness values, taking every tenth
point of the 311-point logarithmic grid on $[0.01,0.8]$. At each
skewness we use the 161 $x$ nodes of
Eq.~\eqref{eq:input-gpd-grid-coordinate}. For each channel and
skewness, we omit points where the direct GPD calculation gives
a total $\mathcal T_c$ below $10^{-12}$ of its largest value
over $x$. This excludes, for example, $x=0$ for the odd quark
combinations, which vanish there by symmetry. The sums for $F_c$ use the same remaining points for every calculation of that channel. The maps also mask points where a scheme's own total vanishes.

To obtain a single fixed fraction for channel $c$, we sum the
two contributions over the display grid before taking their
ratio,
\begin{equation}
  F_c =
  \frac{\displaystyle\sum_{x,\xi}\mathcal C_c(x,\xi)}
       {\displaystyle\sum_{x,\xi}\mathcal T_c(x,\xi)} .
  \label{eq:channel-fixed-fraction}
\end{equation}
Each grid point enters the sums once, so the placement of the
$x$ nodes sets the relative weight of the ERBL and DGLAP
regions. Each representation also supplies its own
$\mathcal T_c$. Thus, for a DD input, $F_c$ gives the fraction
of the variation allowed by the DD representation that the CFFs
determine at the stated precision.

The complement $1-F_c$ has a corresponding interpretation.
Consider unit-norm deformations sampled uniformly in the retained
input space. For each deformation, keep its projection onto the
first $K$ directions and evaluate the resulting GPD on the
display grid. The mean squared difference from the original
channel, summed over the grid and divided by the mean squared
size of the original channel deformation on that grid, is
$1-F_c$.

\section{Numerical results}
\label{sec:results}

The fixed fractions defined in Sec.~\ref{sec:Numerical} quantify how
much of the allowed variation in each input GPD channel the proton
and neutron CFFs determine. In Sec.~\ref{sec:data-generation}, we
specify the sampled skewness values and scales and define the six
schemes used to compare direct GPD and DD inputs at a single scale
and with LO or NLO evolution. In Sec.~\ref{sec:schemes}, we examine
how the fixed fractions change as we add skewness values or scales.
These comparisons show what the Radon transform and QCD evolution
each contribute and which constraints survive numerical refinement.
In Sec.~\ref{sec:constraint-maps}, we map the fixed fraction of each
channel in the $(x,\xi)$ plane, both at the double-precision floor
and after refinement, to identify where the CFFs determine the GPD
and where the shadow ambiguity persists.

\subsection{Kinematics and scheme definitions}
\label{sec:data-generation}

At fixed $t$, we sample 311 logarithmically spaced values of
$\xi$ from $0.01$ to $0.8$ and 16 logarithmically spaced values
of $Q^2$ from $\mu_0^2=m_c^2=1.6641~\mathrm{GeV}^2$ to
$100~\mathrm{GeV}^2$. The full sample includes every combination
of $\xi$ and $Q^2$, without beam-energy or acceptance cuts.
The charm and bottom GPDs vanish at the input scale. We use
four active flavors below the bottom threshold
$m_b^2=17.47~\mathrm{GeV}^2$ and five above it.

Table~\ref{tab:cases} gives the six schemes used in the
comparison. In the direct GPD representation, the input values
are specified separately at each skewness. In the DD
representation, the GPDs at all skewness values are obtained
from the same DD through the Radon transform. For each
representation, we first use only the LO CFFs at $Q=\mu_0$.
We then include CFFs at additional scales, using evolution and
coefficient functions at the same perturbative order. Comparing
the two representations at a given order shows how the choice
of input affects the fixed fractions. Comparing the calculations
within one representation shows what the scale dependence adds
and how the result changes from LO to NLO.

\begin{table}[tb]
\begin{ruledtabular}
\begin{tabular}{lcc}
Calculation & GPD values & DDs \\
\hline
Input scale only & Scheme 1 & Scheme 2 \\
LO evolution and CFFs & Scheme 3 & Scheme 4 \\
NLO evolution and CFFs & Scheme 5 & Scheme 6
\end{tabular}
\end{ruledtabular}
\caption{The six schemes used to determine the fixed GPD
fractions. The input-scale calculations use the LO coefficient
functions. The LO and NLO calculations use up to 16 scales.}
\label{tab:cases}
\end{table}

The proton and neutron measurements separate into isovector
and isoscalar blocks. At the input scale, the proton--neutron
difference probes $H_{T_3/P}$, while the LO proton--neutron sum
probes $4H_{\Sigma/P}+H_{T_8/P}$, up to an overall charge
factor. At LO, sensitivity to the input gluon comes through
its mixing with the quark singlet under evolution. At NLO,
the gluon also contributes directly through its coefficient
function.

With all 16 scales, the real and imaginary parts for the two
targets give $19\,904$ measurement rows, or $9\,952$ per
isospin block. At the input scale alone, each block has
622 rows. The number of unknowns depends on the representation.
After the input stability test of
Sec.~\ref{sec:determined-directions}, the $128\times128$ DD
grid retains $1\,204$ isovector and $3\,613$ isoscalar
directions before an independent $D$-term is included. The
direct GPD grid, with 161 $x$ nodes at each skewness, retains
$23\,947$ and $72\,152$ directions, respectively.

The input-scale calculation provides a baseline with a simple
physical interpretation. At each $\xi$, the imaginary part
fixes the value of the corresponding quark combination at
$x=\xi$, and the real part fixes one principal-value integral
over $x$. For example, a deformation of $H_{T_3/P}$ that
vanishes on the sampled crossover points and leaves these
integrals unchanged gives the same isovector CFFs. Infinitely
many such deformations exist in the continuum. The fixed
fractions at $Q=\mu_0$ show how much these two constraints per
skewness determine within each finite representation.

\subsection{Constraints from the Radon transform and QCD evolution}
\label{sec:schemes}

\begin{figure*}[t]
  \centering
  \includegraphics[width=\textwidth]{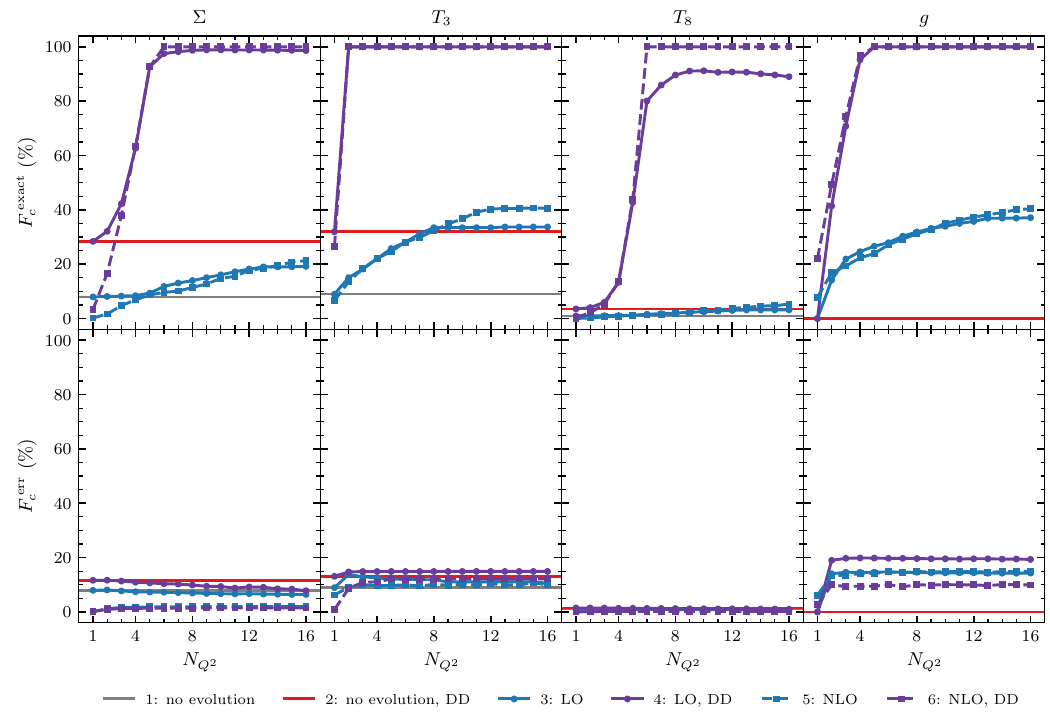}
  \caption{Fixed fraction $F_c$ of Eq.~\eqref{eq:channel-fixed-fraction}
  for each input GPD channel as a function of the number $N_{Q^2}$ of
  sampled scales, with 311 skewness values at each scale. The upper
  panels show $F_c^{\rm exact}$ at the double-precision floor. The lower
  panels show $F_c^{\rm err}$, retaining the leading directions up to
  the first failure of $\sigma_k>3\epsilon_k$. The horizontal lines
  give the results at $Q=\mu_0$ for direct GPD inputs (gray) and DDs
  (red). The blue and purple curves use direct GPD inputs and DDs,
  respectively, with circles for LO and squares for NLO.}
  \label{fig:fixed-q2}
\end{figure*}

Measurements at several skewness values and measurements at several
scales constrain the input GPDs in different ways. In the DD
representation, changing $\xi$ selects a new Radon contour through
the same distribution. Changing $Q^2$ probes the scale dependence
of the CFFs and can distinguish input GPDs that give the same CFF
at $\mu_0$. Figure~\ref{fig:fixed-q2} shows how much of each channel
these measurements fix. The upper panels treat the computed CFF map
as exact down to the double-precision floor. The lower panels show
the fraction carried by the leading directions whose CFF responses
pass the condition of Eq.~\eqref{eq:cff-determined}. Each fraction
is measured relative to the variation allowed by its own input
representation.

The proton--neutron difference isolates $T_3=u-d$, so this channel
shows the effect of the Radon transform without a flavor ambiguity.
At $\mu_0$, each $\xi$ supplies a crossover value and a
principal-value integral. With direct GPD inputs, these constrain
only the values at that $\xi$. All 622 constraints pass the
condition of Eq.~\eqref{eq:cff-determined}, and they fix $9\%$ of
$T_3$. With DDs, the same measurements constrain parameters common
to all skewness values. They fix $32\%$ of $T_3$ at the
double-precision floor. Of the 622 directions counted there, the
first 32 pass the condition of Eq.~\eqref{eq:cff-determined} and
account for $13\%$ of $T_3$.

Adding a second scale at 311 skewness values gives 1244 isovector
measurements. At both LO and NLO they span all 1204 retained
isovector DD directions at the double-precision floor. For direct
GPD values the isovector space has 23\,947 parameters, and the
fixed fraction rises more gradually, reaching $34\%$ at LO and
$41\%$ at NLO with 16 scales. The lower panels of
Fig.~\ref{fig:fixed-q2} give a different measure of the gain from
evolution. With DDs, the LO fraction rises from the single-scale
value of $13\%$ to $15\%$ with two scales and changes little
thereafter. With all 16 scales the NLO fraction is $12\%$. The
corresponding direct GPD fractions are $11\%$ and $10\%$ at LO
and NLO.

The largest gain that survives refinement is in the gluon channel.
The single-scale LO CFF has no gluon contribution. At LO, evolution
couples the input gluon to the quark singlet. With 16 scales the
gluon fixed fraction reaches $19\%$ for DDs and $14\%$ for direct
GPD inputs. At NLO the gluon also enters the coefficient function
directly. Its fixed fractions under refinement are $10\%$ and
$15\%$, respectively. Most of the gain is already present with
two or three scales. The proton--neutron sum at the input scale
probes $4\Sigma+T_8$ at LO. Separating the two quark combinations
remains difficult at the numerical precision of our analysis.
For DDs, the singlet fraction is $12\%$ in the single-scale
calculation, $8\%$ with LO evolution, and $1.5\%$ at NLO. The
leading isoscalar directions now carry part of their variation in
the gluon. The $T_8$ fraction is at most $1.5\%$ in all three.
At the floor, by comparison, the LO DD fractions with 16 scales
reach $99\%$ for $\Sigma$, $89\%$ for $T_8$, and $100\%$ for the
gluon. At NLO all four DD channels reach $100\%$ to the precision
shown.

\begin{figure*}[t]
  \centering
  \includegraphics[width=\textwidth]{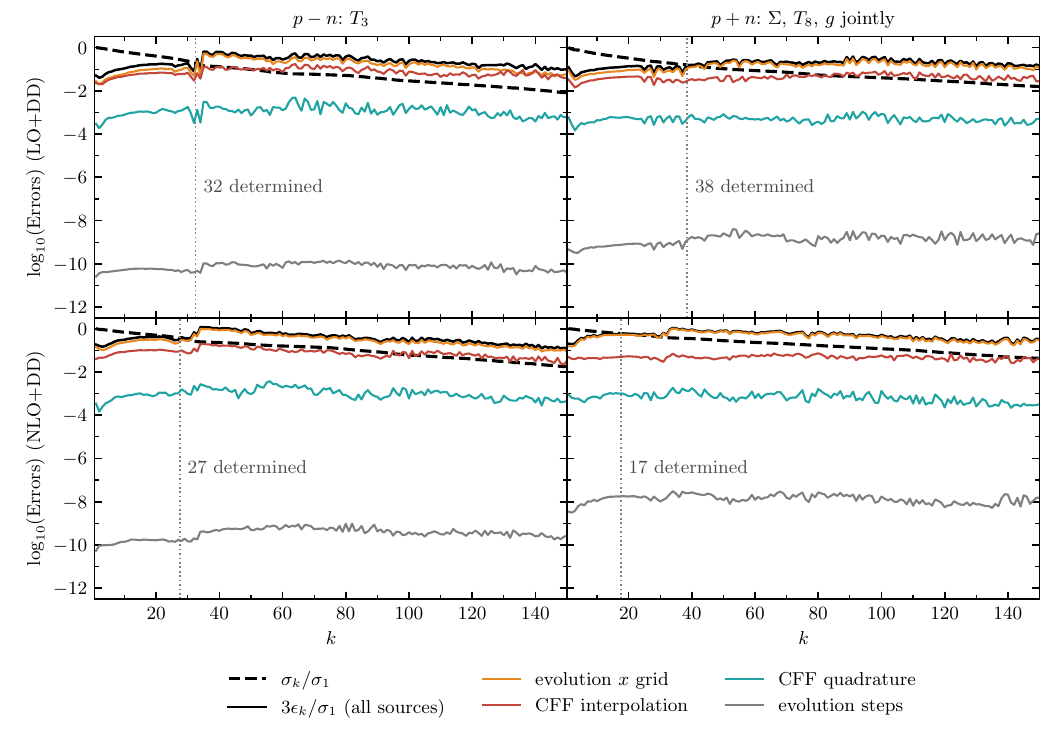}
  \caption{CFF response and numerical error for each singular direction
  $k$ with DD inputs and 16 scales. The upper and lower panels show LO
  and NLO, respectively. The proton--neutron difference isolates $T_3$
  (left), while the sum probes $\Sigma$, $T_8$, and $g$ jointly (right).
  The dashed black curve shows $\log_{10}(\sigma_k/\sigma_1)$ and the
  solid black curve shows $\log_{10}(3\epsilon_k/\sigma_1)$. The colored
  curves show the contributions from individual refinements on the same
  scale. Each vertical dotted line marks the number of leading directions
  that satisfy $\sigma_k>3\epsilon_k$ before the first failure.}
  \label{fig:direction-errors}
\end{figure*}

Figure~\ref{fig:direction-errors} shows why fewer directions pass at
NLO. Refining the $x$ grid used for evolution accounts for
$71$--$91\%$ of the estimated error at the first failure of the test.
Most of the remainder comes from interpolation in the CFF integral.
The CFF quadrature and the number of evolution steps have little
effect there. In the LO DD calculation, 32 isovector and 38
isoscalar directions pass. At NLO the corresponding counts are 27
and 17. In the NLO isoscalar block, the response at the first
failure is still about $0.58\,\sigma_1$. The smaller NLO fractions
thus reflect the accuracy with which the calculation distinguishes
the responses of successive directions.

At each $Q^2$, an independent $D$-term contributes a single real
subtraction constant to the CFF, the same at every $\xi$. Different
scales probe different combinations of its Gegenbauer moments, but
the higher moments have similar scale dependence over the sampled
range. Even at the double-precision floor, only 7 of the 45 retained
$D$-term directions are determined at LO and 14 at NLO with 16
scales. The shape of the $D$-term therefore remains ambiguous even
when the DD contribution is fully determined in the finite basis.

\subsection{Mapping the constraints on GPDs}
\label{sec:constraint-maps}

\begin{figure*}[p]
  \centering
  \includegraphics[width=\textwidth,height=0.83\textheight,keepaspectratio]{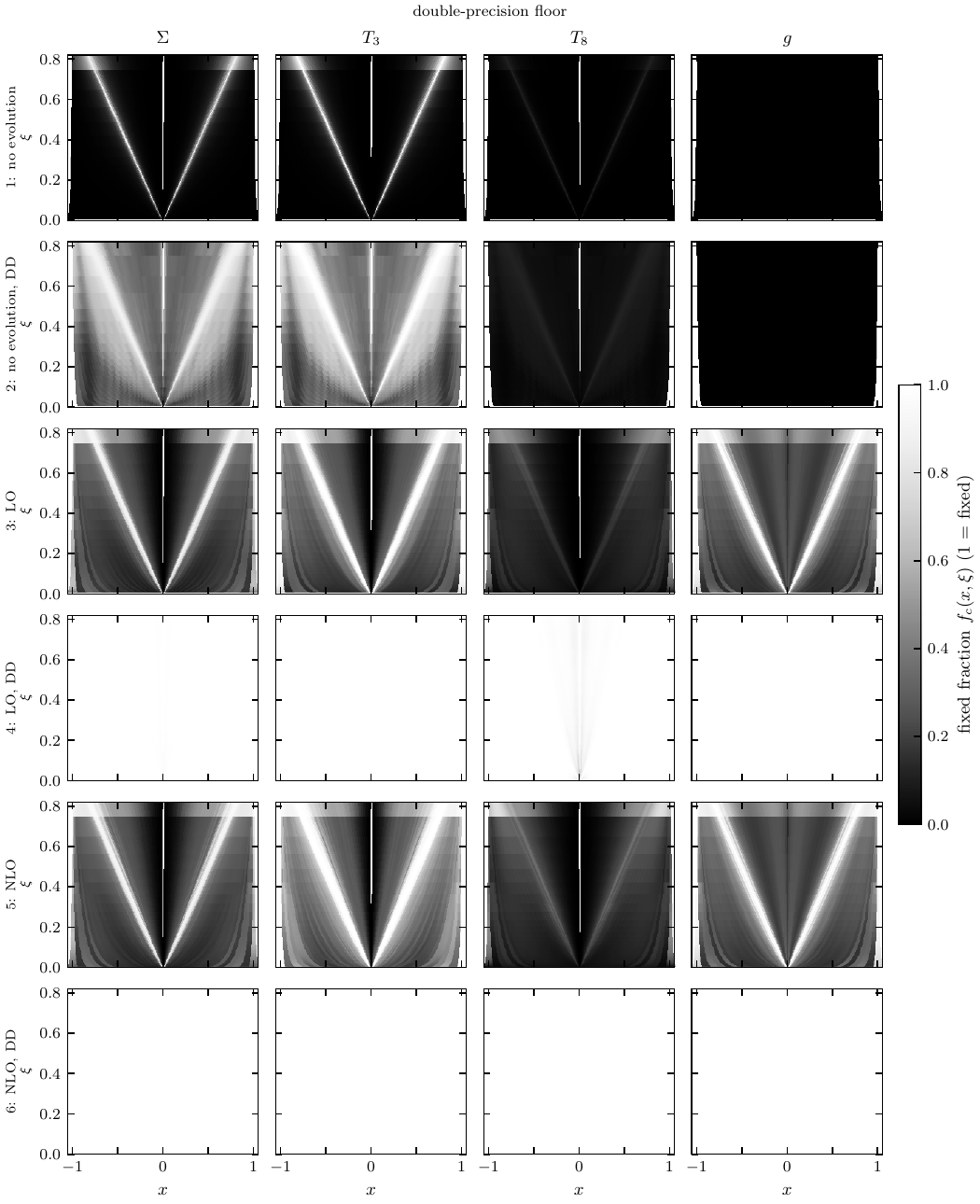}
  \caption{Local fixed fraction $f_c(x,\xi)$ at the double-precision
  floor on the display grid of 32 skewness values and 161 $x$ nodes
  per skewness. Rows give the six schemes and columns give the input channels.
  Schemes 1 and 2 use $Q=\mu_0$ and schemes 3--6 use all 16 scales.
  On the evaluated grid, white denotes a fixed fraction of one and
  black a fraction of zero. Points of vanishing or negligible
  variation are masked and also appear white.}
  \label{fig:maps-floor}
\end{figure*}

\begin{figure*}[p]
  \centering
  \includegraphics[width=\textwidth,height=0.83\textheight,keepaspectratio]{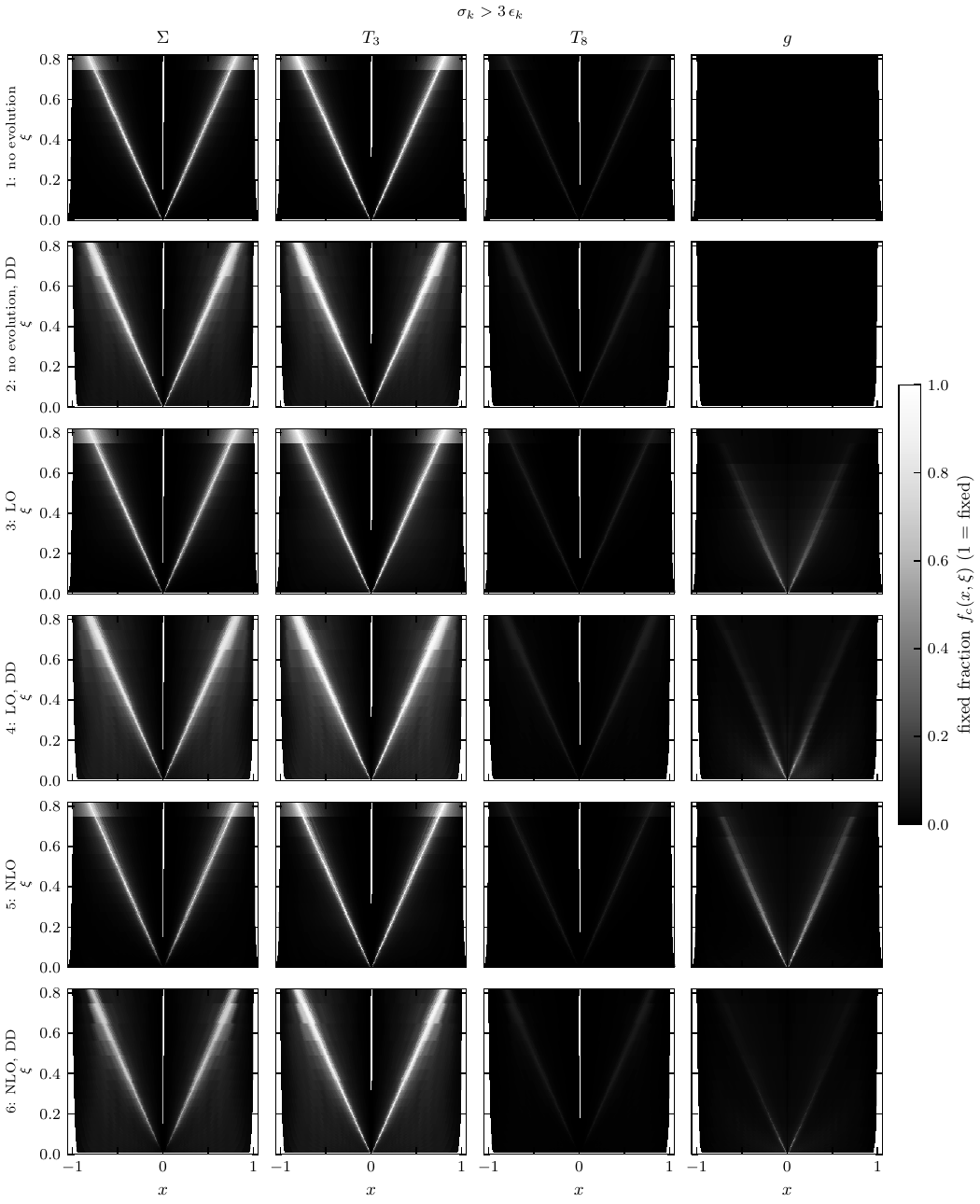}
  \caption{Local fixed fraction on the same grid as
  Fig.~\ref{fig:maps-floor}, retaining the leading directions up to
  the first failure of $\sigma_k>3\epsilon_k$. The ordering of the
  panels, the grayscale, and the mask are the same in both figures.}
  \label{fig:maps-refined}
\end{figure*}

The same fixed fraction can arise from a tight constraint in a
narrow region or a weaker constraint spread over much of the GPD.
To locate the constraints found in Sec.~\ref{sec:schemes}, we show
the local fixed fraction $f_c(x,\xi)$ of
Eq.~\eqref{eq:local-fixed-fraction} for each input channel.
Figures~\ref{fig:maps-floor} and~\ref{fig:maps-refined} use the same
grid and color scale, so each panel can be compared directly across
the two precision criteria.

At the double-precision floor, the direct GPD calculation at $\mu_0$
fixes $T_3$ along $x=\pm\xi$. The LO imaginary part measures the
crossover value and quark parity relates the two lines. The lines
are also visible in $\Sigma$, while $T_8$ is faint and the gluon is
free. With DDs at the same scale, the constraints extend into the
DGLAP regions, $|x|>\xi$. In this representation, a DD grid value
that contributes to the crossover can also contribute to GPD values
away from it. With evolution,
the direct GPD panels develop broader bands in the DGLAP regions,
including in the gluon channel. The evolved DD panels are nearly
white at LO and entirely white at NLO. For example, $T_3$ is
fixed throughout the displayed domain in both calculations. Once
the measurements span a channel's finite input space, its map has
no further spatial structure to reveal.

The condition of Eq.~\eqref{eq:cff-determined} changes this picture most clearly for $T_3$ with
evolved DDs. The bright area that fills the panels at the floor is
now concentrated along the crossover lines. In both $T_3$ and
$\Sigma$ the DD constraints extend into bands on either side of the
lines, particularly at larger $\xi$. Farther into the ERBL region,
$|x|<\xi$, or the DGLAP regions, most of the allowed variation
remains undetermined. The $T_8$ maps are dark almost everywhere.
The gluon shows a weaker crossover signal, most clearly for direct
GPD inputs with evolution. Thus the gluon fractions in
Fig.~\ref{fig:fixed-q2} arise from sensitivity concentrated near the
crossovers.

The white line at $x=0$ in the quark panels marks points where the
GPD vanishes by symmetry. These points are masked. In the DD panels, the points at $x=\pm 1$, where the DD total vanishes, are masked as well.
The brighter strip in the highest skewness bin of the
direct GPD panels has a different origin. The norm gives that row
about half the available variation of its neighbor, so the CFFs
can fix a larger fraction there. The linear $\xi$ axis also makes
this last logarithmic bin appear tall. In the integrated fraction
$F_c$, each row contributes in proportion to its total available
variation, which falls by about a factor of 80 across the sampled
skewness range. The small-$\xi$ rows therefore contribute much more
to $F_c$ than their area in the maps would suggest.

\section{Discussion and Outlook}
\label{sec:conclusions}

In this work, we have developed a framework for determining how
much of the input GPD $H$ can be extracted from DVCS and where
the shadow ambiguity persists. The Radon transform, QCD evolution,
and CFF convolution together define a linear map from the input
parameters to the real and imaginary parts of the proton and
neutron CFFs. An exact shadow deformation lies in the null space
of this map. For deformations that give a nonzero CFF response,
we compare that response with its estimated numerical error.
This allows us to examine the full retained input space and to
quantify the constraints on each GPD channel.

The extent to which the shadow ambiguity can be removed depends
strongly on the numerical precision of the analysis. When we
treat the computed map as exact down to the double-precision
floor, the NLO CFFs determine all retained DD directions in the
Radon contribution. Within this finite basis, they therefore
determine that contribution to the input GPDs throughout the
sampled domain. The independent $D$-term remains an exception.
At each scale it contributes a single real subtraction constant,
so only its scale dependence can distinguish different shapes.
Even at the double-precision floor, the NLO calculation determines
only 14 of the 45 retained $D$-term directions over the sampled
scale range.

The condition of Eq.~\eqref{eq:cff-determined} gives a different picture of what can be
determined at different numerical accuracies. The isovector channel
$T_3=u-d$ illustrates the difference. In the LO DD calculation,
two scales suffice to fix the entire retained $T_3$ distribution
at the double-precision floor. With all 16 scales, only $15\%$
of its allowed variation is fixed under the condition of Eq.~\eqref{eq:cff-determined}.
Near the first failure of this test, the largest change in the
computed CFF response comes from refining the evolution grid in
$x$. Evolution nevertheless provides sensitivity to the input
gluon. In the LO DD calculation, the gluon fixed fraction rises
from zero at the input scale to $19\%$ when the scale dependence
is included.

The maps show where these constraints act. At the working
precision, the strongest constraints on $T_3$ and $\Sigma$ lie
along the crossover lines $x=\pm\xi$. At LO, the imaginary part
of the CFF directly samples the corresponding charge-weighted
quark combination at the crossover. With DD inputs, the
constraints extend into bands around these lines. Farther into
the ERBL and DGLAP regions, appreciable GPD deformations can
produce changes in the CFFs smaller than the numerical accuracy
of the calculation. A precise description of the CFFs can
therefore coexist with substantial freedom in the GPD over much
of the sampled domain.

These conclusions concern exact CFF information at the sampled
kinematics. Each fixed fraction is measured relative to the
variation allowed by its own input representation and depends on
the norm used to compare deformations. The single-scale result
illustrates why the finite basis also matters. With sufficiently
many skewness values, even the LO CFFs at $\mu_0$ fix every
retained isovector DD direction at the double-precision floor.
In the continuum, infinitely many deformations preserve the same
crossover values and principal-value integrals at that scale.

A natural next step is to include experimental uncertainties and
to apply the same analysis to observables with different
sensitivity to the GPDs. Combining their measurement operators
with that of DVCS would show which additional measurements
constrain the shape of the $D$-term or the GPD away from the
crossover lines, where the present analysis leaves the most
freedom.

\textit{Note added.} Two recent studies also address the shadow ambiguity. Using a finite-element representation of DDs,
Ref.~\cite{Cuic:2026wsa} finds that the contribution of specific
shadow distributions to $\operatorname{Im}\mathcal H$ is more
sensitive to mesh refinement than to LO evolution over the scales
considered. In Ref.~\cite{Yu:2026pix}, the authors use an SVD to identify
constrained and shadow directions in a Bayesian reconstruction of
the charge-even up-quark GPD. They compare direct GPD and DD inputs
using pseudodata for flavor-separated amplitudes in DVCS and other
exclusive processes. In our analysis, the quark and gluon inputs
vary simultaneously. Using the real and imaginary parts of the
proton and neutron CFFs at LO and NLO, we quantify how much of
each channel is fixed and identify where in the $(x,\xi)$ plane
those constraints survive numerical refinement.

\begin{acknowledgments}
This work was supported by the U.S. Department of Energy, Office of
Science, Office of Nuclear Physics (NP) and Office of Advanced
Scientific Computing Research (ASCR), through the Scientific
Discovery through Advanced Computing (SciDAC) Program's ASCR--NP
partnership and the FASTMath Institute under
Contract No.~DE-AC02-06CH11357.
\end{acknowledgments}

\bibliography{Refs}
\end{document}